\documentclass[10pt,floatfix,aps,prapplied,longbibliography,twocolumn,groupedaddress,showkeys]{revtex4-2}
\usepackage{amsmath, etoolbox, graphicx, amssymb, siunitx, comment, marginnote, color, soul, bm}
\usepackage{array,booktabs} 
\usepackage[normalem]{ulem}
\usepackage[percent]{overpic}
\usepackage{enumitem}
\DeclareSIUnit\angstrom{\text {Å}}
\begin{document}
\newcommand{\ff}{{\it ff}}
\renewcommand{\vec}[1]{\mathbf{#1}}
\newcommand{\uvec}[1]{{\hat{\textbf{#1}}}}
\newcommand{\DZ}{\Delta Z_s}
\newcommand{\DR}{\Delta R_s}
\newcommand{\DX}{\Delta X_s}
\newcommand{\Zeff}{Z_{eff}}
\newcommand{\rhoc}{\rho_{c}}
\newcommand{\rhovm}{\rho_{vm}}
\newcommand{\nuc}{\nu_{c}}
\newcommand{\nup}{\nu_{p}}
\newcommand{\lambdac}{\tilde\lambda}
\newcommand{\Bi}{B_{i}}
\newcommand{\Biz}{B_{i, z}}
\newcommand{\Hirr}{H^*}
\newcommand{\Zsub}{Z^{(sub)}_{eff}}
\newcommand{\Rsub}{R^{(sub)}_{eff}}
\newcommand{\rhoff}{\rho_{\it ff}}
\newcommand{\rhoffGR}{\rho_{{\it ff}0}}
\newcommand{\rmi}{{\rm i}}
\renewcommand{\Re}{\textrm{Re}}
\renewcommand{\Im}{\textrm{Im}}
\title[Homogeneity of the mixed-state microwave surface impedance in REBCO coated conductors]{Homogeneity of the mixed-state microwave surface impedance and vortex physics in REBCO coated conductors}
\author{Alessandro Magalotti$^{1,2}$}\email{alessandro.magalotti@uniroma3.it}
\author{Andrea Alimenti$^{1,2}$}
\author{Irfan Ahmed$^3$}
\author{Sergio Calatroni$^4$}
\author{Joffre Gutierrez$^3$}
\author{Teresa Puig$^3$}
\author{Enrico Silva$^{1,2}$}\email{enrico.silva@uniroma3.it}
\author{Kostiantyn Torokhtii$^1$}
\author{Pablo Vidal Garc\'{i}a$^{5}$}
\author{Nicola Pompeo$^{1,2}$}\email{nicola.pompeo@uniroma3.it}
\affiliation{\vspace{2mm} $^1$ Department of Industrial, Electronic and Mechanical Engineering, Università Roma Tre, Via Vito Volterra 62, 00136 Roma, Italy}
\affiliation{$^2$ INFN Sezione Roma Tre, 00146, Roma, Italy}
\affiliation{$^3$ ICMAB-CSIC, Campus UAB, 08193 Bellaterra, Spain}
\affiliation{$^4$ CERN, 1211 Geneva 23, Switzerland}
\affiliation{$^5$ University of Oviedo, Department of Electrical Engineering, 33203 Gijón, Spain}
\begin{abstract}
The microwave surface impedance $Z_s$ measured on three samples of REBCO-based coated conductors (CC) with the protective metallic layers removed, sourced from the same commercial tape, is presented and discussed. By exploiting the \text{dielectric-loaded} resonator technique, $Z_s$ is evaluated at ${\sim\qty{16}{\giga\hertz}}$ and ${\sim\qty{26}{\giga\hertz}}$, in the temperature range ${\qtyrange{74}{85}{\kelvin}}$ and under static magnetic fields up to $\qty{1.3}{\tesla}$. The protective metallic layers of REBCO CC samples have been removed to expose the superconducting surface to the microwave electromagnetic field. Highly homogeneous $Z_s$ values are found, also in the mixed state, indicating excellent spatial uniformity of the superconducting properties of industrial REBCO tapes  and the reproducibility of the metallic protective layers removal process. The vortex parameters (vortex viscosity $\eta$, characteristic frequency $f_c$ and creep factor $\chi$) are extracted, allowing to investigate the underlying microscopic dissipation and pinning processes. Comparative analysis with literature data on YBCO single crystals, thin films and  previous generation YBCO-based CC reveals that the present REBCO CC  are characterized by superior pinning properties even at high frequencies, a critical feature for high frequency, large scale applications. Finally, thermal activation phenomena are discussed, emphasizing their critical role in REBCO depending on the temperature range.
\end{abstract}
\maketitle
\section{Introduction}
The microwave properties of superconductors in the mixed state have been studied since longtime \cite{gittleman1966radio}. The study of such properties in YBa$_2$Cu$_3$O$_{7-\delta}$ (YBCO) or, more generally, REBa$_2$Cu$_3$O$_{7-\delta}$ (RE=rare earth), has received a substantial momentum in recent years from their potential role in large-scale fundamental physics experiments. 

The first drive came from the project for the Future Circular Collider (FCC) at CERN \cite{fcc2019fcc,benedikt2025future}, which envisaged REBCO coated conductors (CC) to cover the \qty{90}{\kilo\meter}-long beam screen pipe, predicted to work at a temperature in the range between {\qty{40}{\kelvin}} and {\qty{60}{\kelvin}} for the FCC-hh (hadron collider) project.

Such enormous effort triggered an intense work \cite{Calatroni2016HTSCF,Calatroni_2017,puig2019coated,romanov2020high,Leveratto_2020,calatroni2021high,krkotic2022evaluation,Leveratto_2025,magalotti2026microwave} on assessing various key features: absolute values of the surface impedance $Z_s$ of REBCO in high magnetic fields up to \qty{14}{\tesla} to be lower than in Cu, homogeneity of the surface impedance of CCs, robustness of the pinning effect up to the GHz frequency range and temperatures up to ${\sim{\qty{60}{\kelvin}}}$, and finally the possibility to use the vortex parameters obtained at higher frequencies, where data analysis is simpler and experimental setups are less problematic, to calculate the surface impedance at the lower operating frequency.

A second trigger came from the search for evidence of dark matter \cite{sikivie1985detection,kim2021cosmic}. In particular, experiments have been designed to reveal the possible existence of axions with so called microwave haloscopes \cite{semertzidis2022axion,Cervantes_2024}, based on high-quality factor ($Q$)  cavities resonating in the ${\sim\qty{10}{GHz}}$ frequency range and operating at very low temperatures (tens of mK) and in strong dc magnetic fields. Coating of suitably designed cavities with CCs is expected to be a possible solution: strong pinning of REBCO would ensure robust $Q$ even in strong dc magnetic fields \cite{golm2022thin,ahn2022biaxially,ahyoune2025rades}. Similarly to the requirements for FCC, homogeneity and strong pinning of CCs should be assessed.

Although the needs for FCC-hh are not urgent anymore, since in the first implementation (FCC-ee) a different radiation shielding design will be employed \cite{benedikt2025future}, several questions later addressed common to all large-scale experiments mentioned and to the fundamental understanding of the microwave physics and potential applications of REBCO and REBCO CCs are still unsolved.

CCs exhibit excellent pinning and critical current in DC. Although not specifically optimized for microwave applications, those tapes are commercially available, which makes them attractive and competitive compared to other technologies.

A complication stems from the need to expose the high temperature superconductor (HTS) layer to the electromagnetic (e.m.) field, whence the need to remove the metallic protective layers of the commercially-available CCs, that are covered by silver or other metals on both faces, and to check to what extent the metallic layers removal process affects their response.

At microwave frequencies and in the mixed state, the superconductor microwave response is dominated by the short-range oscillating motion of fluxons.
The dissipative response is affected by strong pinning, that reduces the losses, and by flux creep and vortex core dissipation, that dictate the maximum losses. However, it should be emphasized that the dynamic regime is much different from the typically studied DC regime. Thus, understanding the high frequency electric behavior of REBCO tapes in DC magnetic fields has become decidedly relevant.

The reliable determination of $Z_s\,(T,H,f)$ ($f$ is the frequency) in CCs is subjected to several limitations. In particular, techniques like the Corbino disk \cite{wu1995frequency} or coplanar resonator patterned on YBCO thin films \cite{powell1998field} cannot be implemented due to the metallic substrate. Thus, resonant cavities have been employed since the very first attempts at measuring $Z_s$ in CCs in the mixed state \cite{torokhtii2016coated,pompeo2018coated}

This work aims at: (i) assessing whether after removal of the protective metallic layers, REBCO CCs have mixed state microwave properties homogeneous enough to neglect minor sample-to-sample variations in the vortex parameters, thereby validating both the uniformity of the industrial REBCO deposition and the reproducibility of the metallic layers removal process; (ii) measuring the vortex-state  parameters that determine the high-frequency vortex response; (iii) comparing the obtained data with literature data in thin films and single crystals, to check to what extent the microwave properties of cleaner YBCO are retained by CCs, and (iv) evaluate the impact of thermally activated phenomena on the microwave response of REBCO tapes in view of possible applications. 

To achieve these objectives, $Z_s$ has been measured in REBCO CCs at temperatures ${T \geq \qty{74}{\kelvin}}$ and under static magnetic fields ${\mu_0H \leq \qty{1.3}{\tesla}}$, with \text{e.m.} fields at frequencies of ${\sim\qty{16}{\giga\hertz}}$ and ${\sim\qty{26}{\giga\hertz}}$. The chosen measuring conditions allow to demonstrate uniformity, to detect thermal flux creep effects even at low magnetic fields, and to compare the results to laboratory-grade samples, including YBCO epitaxial films \cite{powell1998field,Pambianchi_coplanarYBCO}, single crystals \cite{maeda2005microwave,tsuchiya2001electronic}, and previous generation YBCO CCs \cite{torokhtii2016coated,pompeo2018coated,pompeo2019coated}.

The paper is organized as follows. Sec.~\ref{sec:theory} summarizes the relevant theoretical models. Sec.~\ref{Experimental}  reports the main sample features and the description of the microwave method. Sec.~\ref{sec:homogeneity} reports the measurements of the surface impedance with the resulting excellent homogeneity. Sec.~\ref{sec:vortex} reports the derivation of the vortex parameter and the discussion of the underlying physics, as well as the comparison with literature data. Sec.~\ref{sec:conc} presents short conclusions on the quality of CCs and on the impact on applications.
%
\section{Theoretical background}
\label{sec:theory}
For the vast majority of low-loss conductors applications, at high frequency and for TEM waves at normal incidence \cite{chen2004microwave}, $Z_s$ for bulk materials in the local limit is usually written as 
\begin{equation}\label{Zs}
    Z_s = \sqrt{\text{i}\omega\mu_0\tilde\rho},
\end{equation}
where $\mu_0$ is the vacuum magnetic permeability, ${\omega = 2\pi f}$ is the angular frequency of the $e.m.$~wave and $\tilde\rho$ is the conductor resistivity that in superconductors at ${T < T_c}$ is a complex quantity. Quasiparticles, superfluid and vortex motion (in the mixed state) contribute to $\tilde\rho$. For ${T\lesssim 0.95\;T_c}$ the quasiparticles dissipative contribution is neglected and one can write
\begin{equation}
\label{eq:rho_full}
    \tilde\rho \approx \text{i}\omega\mu_0\lambda_L^2 + \tilde\rho_{vm}.
\end{equation}
where $\lambda_L$ is the London penetration depth and $\tilde\rho_{vm}$ is the complex vortex motion resistivity. The surface impedance $Z_{s}$ can then be written as
\begin{equation}
\label{Zs_rad}
    Z_{s} \approx \sqrt{\text{i}\omega\mu_0\left(\text{i}\omega\mu_0\lambda_L^2+ \tilde\rho_{vm}\right)}.
\end{equation}
Cooper pair breaking effects should be included when approaching $T_c$ or $B_{c2}$, and $\lambda_L$ can be approximated as 
\cite{coffey1991unified,tinkham1996introduction}
\begin{equation}\label{eq:lambda}
	\lambda_L(t,b) = \frac{\lambda_{L0}}{\sqrt{(1-t^2)(1-b(t))}},
\end{equation}
where $\lambda_{L0}$ is the London penetration depth at zero temperature and zero field, ${t = T/T_c}$ and ${b(t) = B/B_{c2}(t)}$ are the reduced temperature and magnetic field, respectively. The $b(t)$ dependence takes into account the field-induced pair-breaking effects \cite{coffey1991unified,tinkham1996introduction}, and the $t^2$ dependence is a good approximation for YBCO cuprate superconductors \cite{tinkham1996introduction,AnlageLambdaYBCO,ghigo2025heavy,ghigo2026combined}.

At high frequencies the vortex dynamics is extremely short-range, so that the mutual forces between vortices only define the equilibrium positions (vortex matter states) where vortices oscillate around. In this case, the vortex motion resistivity $\tilde\rho_{vm}$ can be obtained within the mean-field approximation \cite{golosovsky1996high} by solving the equation of motion for an isolated fluxon. Neglecting fluxon mass and Hall effect \cite{Kopnin_2002}, taking into account the Lorentz and thermal forces, one writes \cite{coffey1991unified}
\begin{equation}\label{eq moto flux}
	\textbf{J}\times\hat{\textbf{n}}\Phi_0 + \textbf{F}_{thermal} = \bm{\eta}\textbf{v} + \nabla {V}_p.
\end{equation}
where $\hat{\textbf{n}}$ is the unit vector along the vortex core; $\textbf{J}$ is the current density, ${\Phi_0\approx2.07\times10^{-15}\,\unit{\weber}}$ is the flux quantum, $\bm{\eta}$ is the viscous drag coefficient tensor, $\textbf{v}$ is the fluxon velocity and ${V}_p$ is the pinning potential. For short-range oscillations, ${\nabla {V}_p\simeq -k_p \mathbf{x}}$, the elastic recall force with pinning constant $k_p$. In Equation \ref{eq moto flux}, all parameters are expressed per unit length in the International System of Quantities (ISQ). In the harmonic regime, within the London approximation (${B\approx\mu_0H}$), and for uniaxially anisotropic superconductors (like REBCO) with in-plane currents and normally applied magnetic field, the resulting scalar expression for  $\tilde\rho_{vm}$  firstly proposed by Coffey and Clem reads \cite{coffey1991unified,coffey1992theory}
\begin{equation}
\label{cc_equation}
    \tilde\rho_{vm} = \frac{\Phi_0B}{\eta} \left(\frac{\chi+\text{i}\frac{f}{f_c}}{1+\text{i}\frac{f}{f_c}}\right).
\end{equation}
where $f_c$ is the characteristic frequency that separates the low and high dissipation regimes, ${0\leq\chi\leq1}$ is the adimensional creep factor associated to fluxons thermal activation and ${\rho_{ff} = \Phi_0B/\eta}$ is the free-flux flow resistivity. Equation \ref{cc_equation} represents a wider class of vortex motion relaxational dynamics \cite{pompeo2008reliable,silva2017vortices}, with the differences among different models confined to only a redefinition of the parameters. With no thermal forces (${\chi = 0}$), one obtains the well-known Gittleman and Rosenblum model \cite{gittleman1966radio}. The so-called depinning frequency defined in the latter model, $f_p=k_p/2\pi\eta$, is linked to $f_c$ by the Equation 
\begin{equation}
    f_p = f_c\left(1-\chi\right)\frac{I_0(u/2)}{I_1(u/2)},
\end{equation}
where ${u = U_p/k_B T}$ is the normalized pinning energy barrier, ${\chi = [I_0(u/2)]^{-2}}$ \cite{pompeo2008reliable,silva2017vortices}, $k_B$ is the Boltzmann constant and $I_0$ and $I_1$ are the modified Bessel functions of the $1^{st}$ kind and order $0$ and $1$, respectively.
%
\section{Experimental section}
\label{Experimental}

\subsection{Samples}
\label{sec:samples}
In this work, the microwave properties of three samples, cut from a single commercial \text{REBCO-coated} conductor (SuperPower Inc.~\cite{SUPERPOWER}), have been investigated and compared. The REBCO cuprate (${\text{[Gd,Y]Ba}_2\text{Cu}_3\text{O}_{7-\delta}}$) was grown by metal-organic chemical vapor deposition (MOCVD) and was engineered to incorporate artificial pinning centers (APCs) with various microscopic structures \cite{romanov_phdthesis}: 2D columnar twin/grain boundaries (intrinsic lattice defects), 3D small nanoparticles and  1D columnar nanorods (artificially introduced defects). In order to expose the superconducting layer to the microwave radiation, the tape was mechanically processed at the ``Institut de Ciència de Materials de Barcelona'' (ICMAB-CSIC) laboratories, to remove the metallic protective layers \cite{Telles_2023,Nikki_HybridBS}, and then cut into three square-shaped portions of area ${\approx\qty{140}{\square\mm}}$ (see Table~\ref{tab:Nastri}). With this method, the copper stabilizer and the silver overlayer were removed from both sides and a multilayer structure, made of a Hastelloy substrate ($\qty{50}{\micro\metre}$), a dielectric buffer stack (${\sim\qty{0.2}{\micro\metre}}$) in between and the superconducting layer on top (nominally ${\sim\qty{1.6}{\micro\metre}}$), was left \cite{SUPERPOWER}. We checked that a variation up to $20\%$ in REBCO thickness with respect to the nominal value leaves the calculated vortex motion parameters, reported in Section \ref{sec:vortex}, within the experimental uncertainties. A conceptual sketch of the REBCO-coated conductor architecture is shown in Figure \ref{fig:HK_reson}, panel b.
\begin{table}
  \centering
  \renewcommand{\arraystretch}{1.5}
  \begin{tabular}{lccc}
    \hline
    Sample& $\#1$& $\#2$& $\#3$\\
    \hline
    \hline
    Area$\,[\unit{\milli\metre\squared}]$& 138& 144& 150\\
    \hline
    $f_{r,011}\,[\unit{\giga\hertz}]$& 16.49&16.28 & 16.28\\
    \hline
    $G_{011}\,[\unit{\ohm}]$& 567& 581& 581\\
    \hline
    $f_{r,021}\,[\unit{\giga\hertz}]$& 26.69& 26.54& 26.54\\
    \hline
    $G_{021}\,[\unit{\ohm}]$& 1998& 2060& 2060\\
    \hline
  \end{tabular}
  \caption{REBCO samples properties and microwave measurement details (see text, Sections \ref{sec:samples} and \ref{sec:meastech}).}
  \label{tab:Nastri}
\end{table}
%

\subsection{Measuring technique and procedure}\label{sec:meastech}
Measurements were performed at different temperatures and magnetic fields: the measurement cell was inserted into an Oxford cryostat placed between the polar expansions of a Bruker electromagnet. The magnetic field was oriented along the REBCO ${c\text{-axis}}$, perpendicular to the samples surface \cite{SUPERPOWER}. Measurements at fixed temperature and swept magnetic field and vice versa were carried out. At each temperature, four distinct magnetic field sweeps over the range ${\qty{-1.3}{\tesla} \leq \mu_0 H \leq \qty{1.3}{\tesla}}$ were performed, and their average was taken as the effective sample response. At $T\geq\qty{80}{\kelvin}$ no hysteretic behaviour is detected. At the lowest temperature $T=\qty{74}{\kelvin}$, a small hysteresis of the order of $1\%$ of the full scale is measured, which is neglected in the analysis since very small. This is consistent with the finite thermal creep values $\chi$ found, see Sec.\ref{sec:creep}.

\begin{figure}[!htbp]
	\centering
	\includegraphics[width=0.4\textwidth]{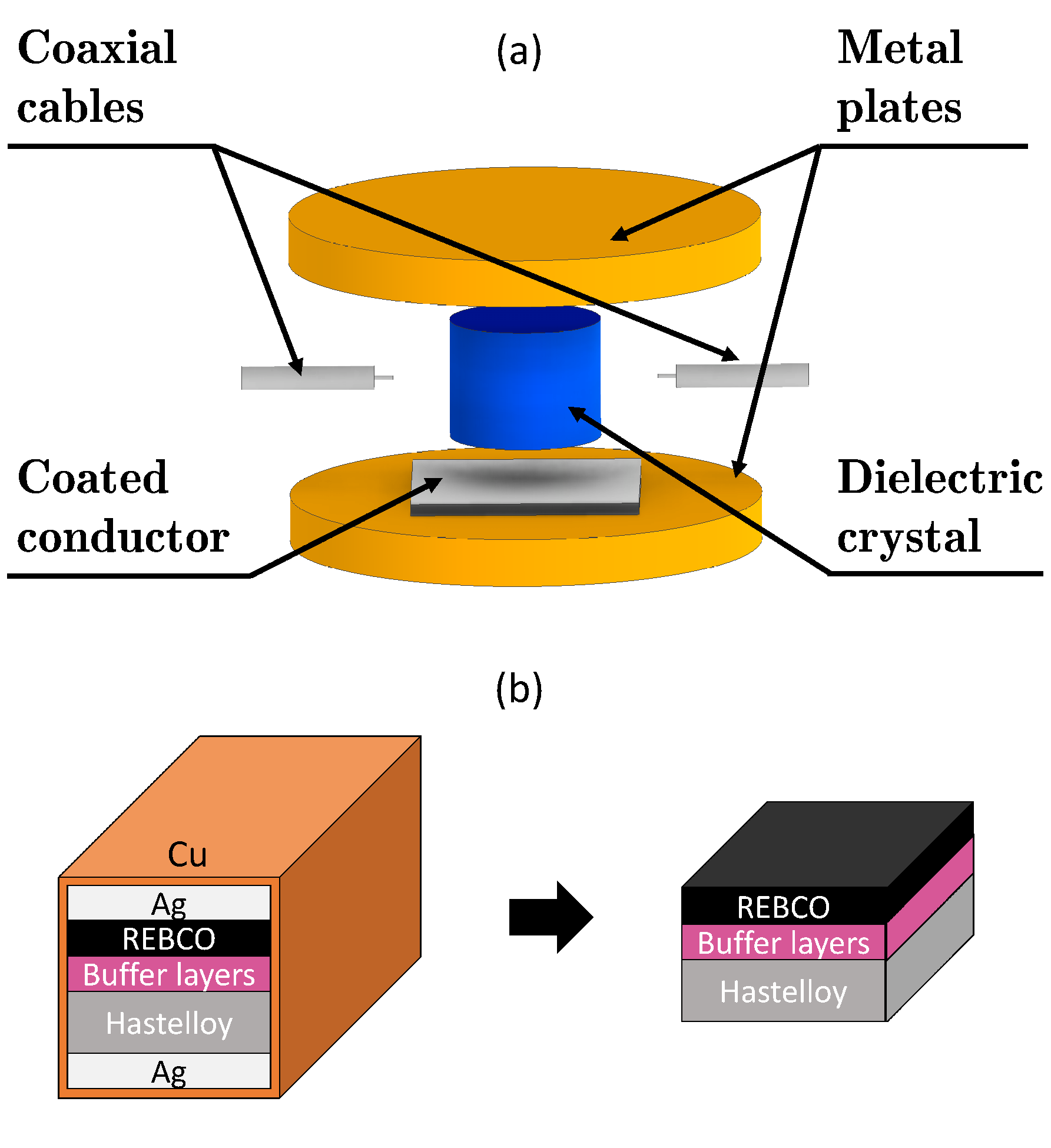}
	\caption{Top: Sketch of the dielectric-loaded cylindrical resonator (Hakki-Coleman design). Bottom: Sketch of the REBCO-coated conductor architecture before and after the metallic layers removal process.}
	\label{fig:HK_reson}
\end{figure}

The measurement cell consists of a multi-mode Hakki-Coleman  \cite{HakkiColeman1960} dielectric-loaded cylindrical resonator (see Figure \ref{fig:HK_reson}, panel a), which is utilized to determine $Z_s$ with high sensitivity \cite{chen2004microwave}. This resonant device is made of bulk copper, has an internal radius of $\qty{9.32(0.02)}{\milli\metre}$ and it is loaded with a cylindrical sapphire crystal (Al$_2$O$_3$), with radius of $\qty{3.65(0.02)}{\milli\metre}$. The electromagnetic modes used to probe $Z_s$ are the transverse electric TE$_{011}$ and TE$_{021}$, resonating at ${f_{r,011}\approx \qty{16.3}{GHz}}$ and  ${f_{r,021}\approx \qty{26.5}{GHz}}$, respectively. For the evaluation of the vortex parameters, the determination of the characteristic, $f_c$, or depinning, $f_p$ frequencies is essential. The highest sensitivity is attained when the measuring frequencies are comparable to the pinning frequency \cite{pompeo2021method}. Based on previous studies on YBCO \cite{romanov2020high,maeda2005microwave,ghigo2025heavy}, that placed $f_c$ or $f_p$ in the tens of GHz range, we chose the measuring frequencies here employed.

The sample under investigation can be inserted between one of the resonator bases and the sapphire crystal, so that the end-wall perturbation technique can be applied \cite{chen2004microwave}: changes of the quality factor $Q$ and of the resonant frequency $f_r$ reflect changes of the surface impedance $Z_s$, as detailed below.  

\begin{figure}[!htbp]
    \centering
    \includegraphics[width=0.9\columnwidth]{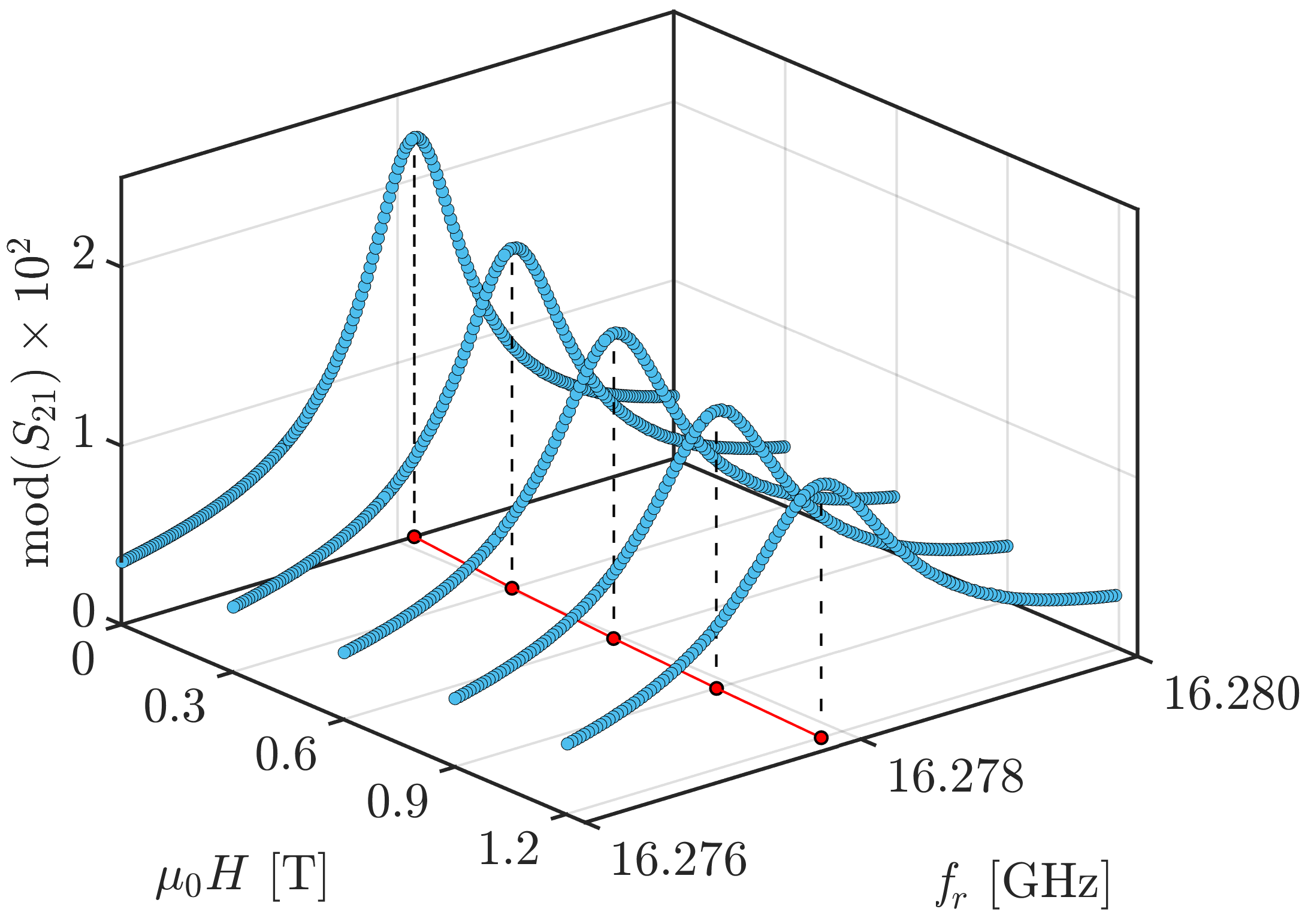}
    \caption{Examples of the magnitude of the transmission scattering parameter $S_{21}$, taken from the magnetic field sweep measurements on ${\text{Sample}\,\#2}$ at ${T = 85\,\unit{\kelvin}}$. The graph is in linear scale and $|S_{21}|$ is reported at fixed magnetic fields of 0, \qty{0.3}{\tesla}, \qty{0.6}{\tesla}, \qty{0.9}{\tesla} and \qty{1.2}{\tesla}, respectively. The red line highlights the magnetic field induced $f_r$ shift.}
    \label{fig_ref:S21}
\end{figure}

The standard experimental procedure begins with the measurement of the resonator scattering parameter matrix $[S_{ij}]$ \cite{chen2004microwave}, collected with a \text{Rohde $\&$ Schwarz} ZVA40 vector network analyzer. An example of a typical measured $|S_{21}|$ set for the TE$_{011}$ mode is reported in Figure \ref{fig_ref:S21}. From these data, the unloaded quality factors $Q_{011},Q_{021}$ and resonant frequencies $f_{r,011},f_{r,021}$ for the two modes are obtained with proper numerical fitting algorithms \cite{alimenti2019challenging}. All the details on this technique are extensively discussed in \cite{alimenti2019challenging,Kajfezdarko_Qfactor,Mazierska_Precise}; here only the main equations are reported. Within the small perturbation regime, a differential approach can be implemented and $Z_s$ variations induced by field or temperature changes (later denoted as $\Delta$-quantities) can be directly calculated from the $Q$ and $f_r$ shifts, with the equations
\begin{subequations}
\label{eq:DeltaZ}
\begin{align}
\label{eq:DeltaR}
\Delta R_{s,x} &= R_{s,x}-R_{s,ref} = G_x\left(\frac{1}{Q_x} - \frac{1}{Q_{ref}}\right),\\
\label{eq:DeltaX}
\Delta X_{s,x} &= X_{s,x} - X_{s,ref} = -2G_x\left(\frac{f_{r,x}}{f_{r,ref}}-1\right),
\end{align}
\end{subequations}
where $G_{x}$ is the geometrical factor and ${x = 011,\,012}$ refers to the involved TE mode. In Equations \ref{eq:DeltaZ}, the subscript ``$ref$'' denotes the reference values, $i.e.$~that are known theoretically or independently measured. For instance, in the magnetic field sweeps performed in this work, ${R_{s,ref} = R_s(B = 0) \simeq 0}$, because far from $T_c$ residual surface resistance values are well below the resonator sensitivity (${\sim\qty{0.1}{\milli\ohm}}$ \cite{alimenti2019challenging}) and ${X_{s,ref} = X_s(B = 0) \approx \omega\mu_0\lambda_L}$ (see Equations \ref{Zs_rad} and \ref{cc_equation}). It is also crucial to recall here that the experimental data do not provide the absolute $X_{s}$ and thus $\lambda_{L0}$ becomes an additional parameter to consider into the calculations. In this case, for the REBCO samples ${\lambda_{L0} = \qty{150}{\nano\metre}}$ was taken from literature \cite{tinkham1996introduction,AnlageLambdaYBCO,ghigo2025heavy}. The nominal values of ${f_{011},\,f_{021}}$
, as well as ${G_{011},\,G_{021}}$ (calculated with $e.m.$~simulation of the whole microwave device \cite{torokhtii2020estimation}), are reported in Table~\ref{tab:Nastri}. 
From now on, since the $f_r$ values are very close to each other, we will use the nominal values ${f_{011} = 16.3\,\unit{\giga\hertz}}$ and ${f_{021} = 26.5\,\unit{\giga\hertz}}$ to indicate the measuring frequencies. True numerical values were retained in all calculations, though.
%

As addressed in the Appendix, before performing the average among the four magnetic field sweep branches, the measurements were cleaned from anomalies and systematic effects
\footnote{
In particular, an EPR resonance appears at low fields, as described in the Appendix.
}.
Then, the vortex motion parameters were estimated from the cleaned $R_s$ and $X_s$: combining together Equations \ref{Zs_rad} and \ref{cc_equation} a nonlinear system of equations was obtained and the parameters were extracted with a least-mean-square minimization algorithm (Levenberg-Marquardt method). Since three parameters (${\eta,\,f_c,\,\chi}$) are unknown, a minimum of three independent measurements are necessary to completely solve the system of equations, $i.e.$~the implementation of multi-frequency measurements is essential to obtain the necessary number of independent data. This approach is crucial to ensure convergence and uniqueness in numerical inversion methods.
The results are discussed in Section \ref{sec:vortex}.
\begin{figure*}[!htpb]
    \centering
    \includegraphics[width=0.9\textwidth]{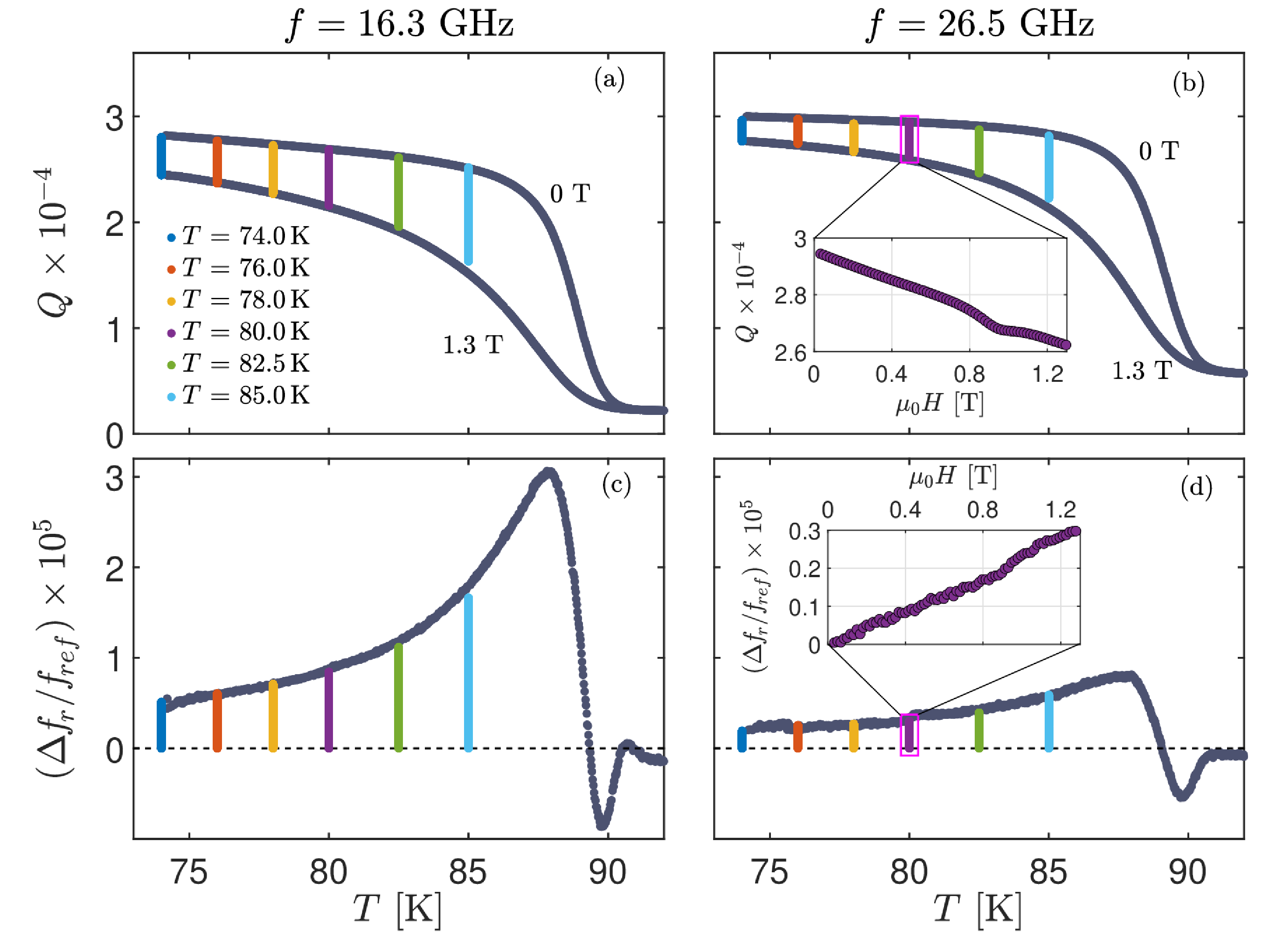}
    \caption{Raw data from the measurements on ${\text{Sample}\,\#2}$ for both measuring frequencies. Panels (a) and (b): data for $Q(T)$ at $\mu_0 H = 0$ and $\qty{1.3}{\tesla}$, dark grey, and for $Q(H)$ at fixed $T$, coloured symbols. Panels (c) and (d): data for $\Delta f_r(T)/f_{ref}$ at $\mu_0 H = \qty{1.3}{\tesla}$, dark grey, and for $\Delta f_r(H)/f_{ref}$ at fixed $T$, coloured symbols.  Insets: examples of magnetic field sweep measurements at $T=\qty{80}{\kelvin}$.}
    \label{fig_ref:Somma_DeltaQef}
\end{figure*}
%
%
\subsection{Uncertainties}
The  uncertainties on the derived vortex parameters were treated following a standard iterative Monte Carlo procedure,  here shortly summarized:
\begin{enumerate}[label=(\alph*)]
	\item The uncertainties on $Q$ ($2.2\%$), $f_r$ ($6\;\text{ppm}$) and $G$ ($1\%$) have been assumed as previously determined in \cite{torokhtii2020estimation} for the resonator used in this work.
	\item The uncertainties on $R_s$ and $X_s$ were then obtained using standard propagation formulas from Equations~\ref{eq:DeltaZ} assigning to $Q$ and $f_r$ Gaussian and to $G$ uniform statistical distributions.
	\item The $R_s$ and $X_s$ distributions were numerically propagated into the theoretical model (Equations \ref{Zs_rad} and \ref{cc_equation}) and the $\eta$, $f_c$ and $\chi$ output distributions obtained.
    \item For all the vortex parameters, the mean values and the standard deviations of the distributions were taken as measured value and their uncertainties, respectively.
\end{enumerate} 
%
%
\subsection{Measurements reliability}
Measurements at variable temperature with a resonant system can be especially delicate and affected by little reproducibility. We then checked the consistency between the measurements taken at fixed field and variable temperature with the measurements taken at fixed temperature and variable field, as summarized in Figure~\ref{fig_ref:Somma_DeltaQef}, where all the measurements performed on ${\text{Sample}\,\#2}$ are reported together. 

Panels (a) and (b) report the raw measurements of the quality factor for the two resonant modes. The gray curves represent $Q(T;H)$ taken at $\mu_0 H=0$ and $\mu_0H=\qty{1.3}{\tesla}$. Color bars represent measurements of $Q(H;T)$ taken at fixed temperatures by sweeping the magnetic field.

Panels (c) and (d) report the same plot for the resonant frequencies. Here, the zero-field temperature-dependent resonant frequency has been subtracted to emphasize the small change of the resonant frequency, ${\Delta f_r(T,H)=f_r(T,H)-f_{ref}}$ and we report $\Delta f_r(T,H)/f_{ref}$, where $f_{ref} = f_r(H=0,T)$.

Figure \ref{fig_ref:Somma_DeltaQef} highlights the excellent agreement among temperature and field-sweeps, demonstrating high consistency and reliability of the measurements. Of particular relevance is the consistency of the $f_r$ data, which demonstrates the excellent repeatability and stability with temperature of the entire resonator.   
%
\section{Assessment of the homogeneity of the samples}
\label{sec:homogeneity}
\begin{figure}[!htbp]
	\centering
	\includegraphics[width=0.45\textwidth]{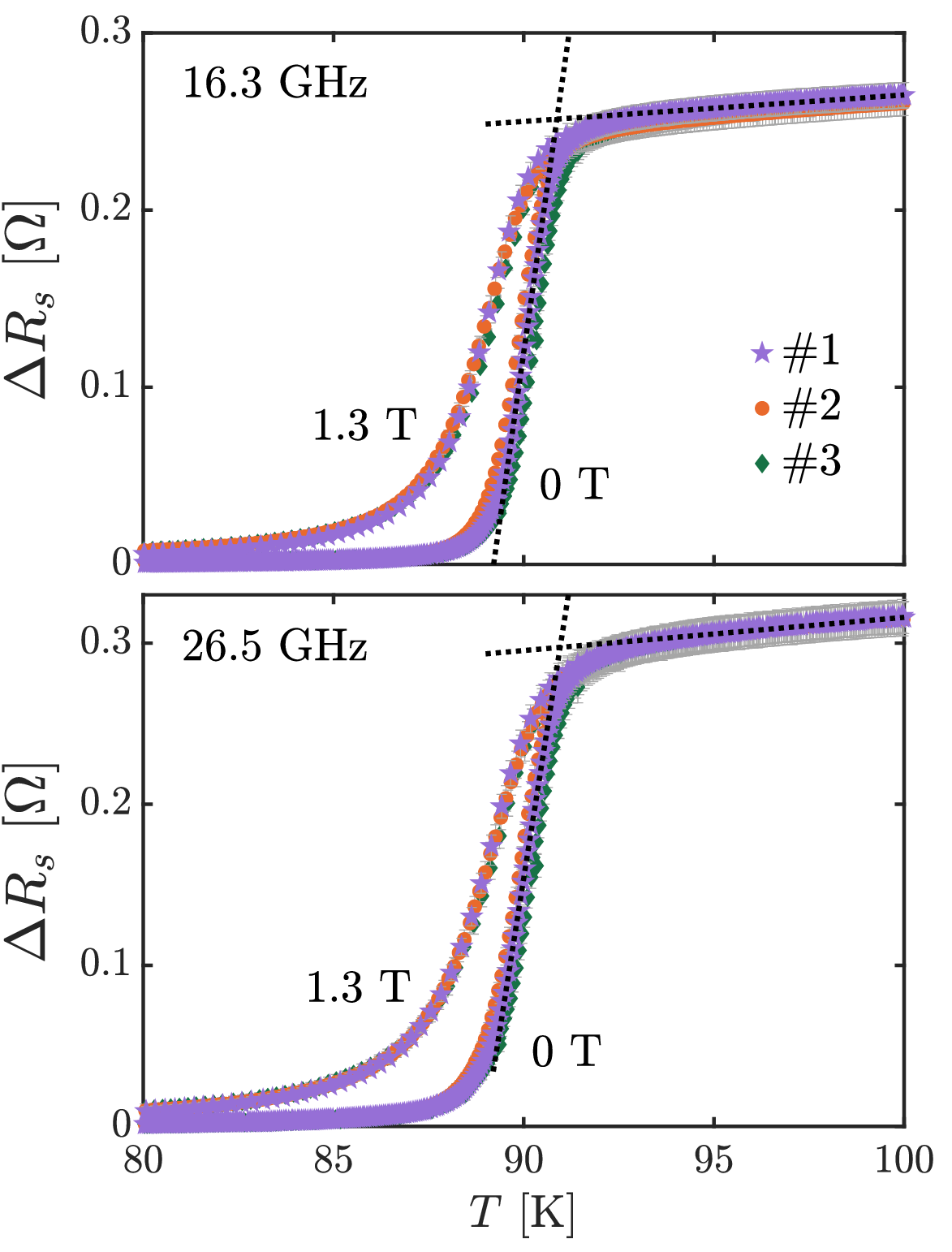}
	\caption{$\Delta R_s$ temperature sweeps of the three REBCO samples at fixed magnetic field values of $0$ and $\qty{1.3}{\tesla}$, for the two TE modes respectively. Uncertainties exceed the size of the data point only close to the normal state, and are reported in shaded gray.}
	\label{fig_ref:tsw}
\end{figure}
\begin{figure}[!htbp]
	\centering
	\includegraphics[width=0.45\textwidth]{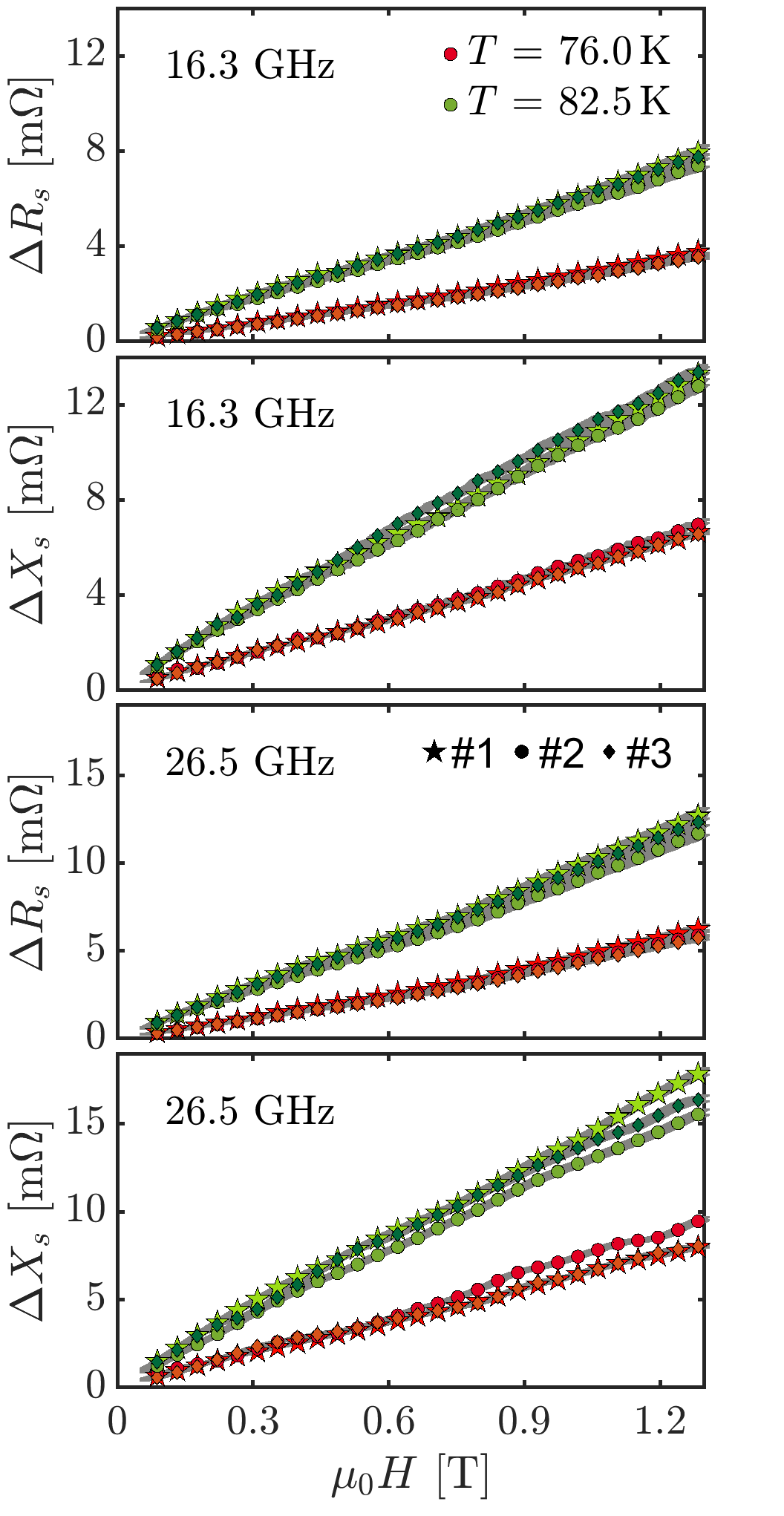}
	\caption{$\Delta R_s$ and $\Delta X_s$ magnetic field sweeps of the three REBCO samples at nominal temperatures of $\qty{76.0}{K}$ and $\qty{82.5}{K}$, for the two TE modes respectively. The gray region denotes the confidence interval of the data and only 20 $\%$ of the data is plotted.}
	\label{fig_ref:hsw}
\end{figure}
The first purpose of this work is to check the spatial uniformity of the industrial MOCVD deposition combined with the metallic layers removal process of the REBCO tapes, in view of RF applications in the mixed state. The microwave surface impedance $Z_s$ of three distinct samples cut from different sections of a commercial CC were comprehensively investigated. The samples homogeneity was assessed using both field and temperature sweeps at fixed frequencies (${f_{011}\simeq \qty{16.5}{GHz}}$ and ${f_{021}\simeq\qty{26.5}{GHz}}$).

\begin{figure}[!htbp]
	\centering
	\includegraphics[width=0.49\textwidth]{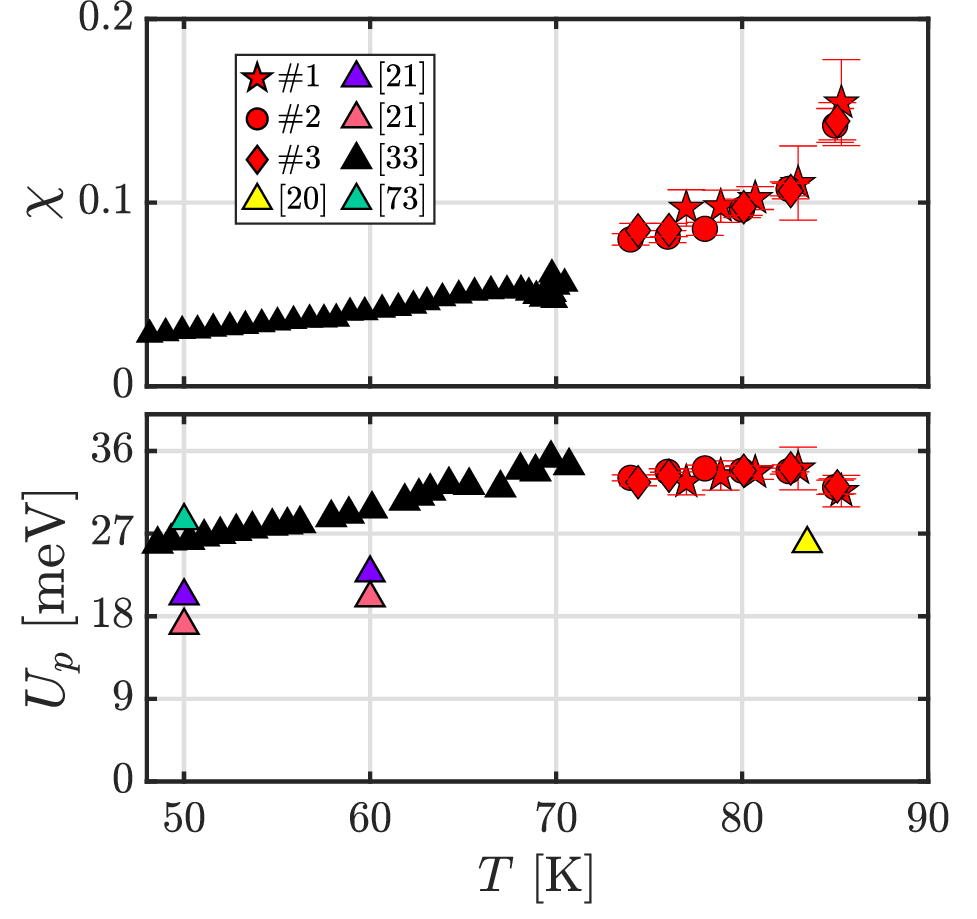}
        \caption{Temperature dependence of the creep factor $\chi$ and pinning energy $U_p$ in CCs at $\mu_0H = 1\,\unit{\tesla}$ (red symbols). Thin YBCO films $U_p$ and $\chi$ data (triangles) were taken from \protect\cite{wu1995frequency,powell1998field,ghigo2026combined,belk1996frequency}.}
	\label{fig_ref:param_T2}
\end{figure}

Figure \ref{fig_ref:tsw} reports the surface resistance as a function of temperature, at fixed magnetic fields, $R_s(T,H)$, in all samples. It is apparent that the three samples behave identically both at zero field, with a consistent critical temperature ${T_c \approx \qty{90}{\kelvin}}$, and at finite static magnetic field, ${\mu_0H \simeq \qty{1.3}{\tesla}}$. It should be here noted that microwaves probe the entire surface and, with a depth of a few penetration depths, the volume of the samples. Thus, sufficiently large inhomogeneity in the sample volume would appear as a deformation of the superconducting transition even in zero applied field. The superposition of the transitions points to an excellent uniformity of the samples. However, the effect of vortex motion must be checked carefully: {in this case the difference in small defects (of the order of the coherence length) would give different pinning properties and ultimately a different field-induced surface impedance. A more accurate check for the vortex state relies on measurements of both the surface resistance and reactance at fixed temperature.

Figure~\ref{fig_ref:hsw} reports the field-sweeps $\Delta R_s(H)$ and $\Delta X_s(H)$ in three samples at selected temperatures. The accurate temperature control and stability within ${\pm 5\,\unit{\milli\kelvin}}$ allowed us to reliably obtain the shift in resonant frequency, whence the shift in surface reactance $\Delta X_s(H)$ (see Equation \ref{eq:DeltaX}). Also in this case the curves of $\Delta R_s(H)$ and $\Delta X_s(H)$ of the three samples almost overlap, thus reinforcing the statement of excellent homogeneity of the samples under study also in the vortex-state.
%
\section{Vortex motion physics in REBCO tapes}
\label{sec:vortex}
Once the samples homogeneity has been assessed from the raw data, the derivation of the vortex motion parameters allows to shed more light on the physics of the studied material. The data analysis was performed on the basis of Equations \ref{Zs_rad} and \ref{cc_equation}, that is assuming a relaxational dynamics. This approach accounts for possible thermal fluctuations. It should be stressed that the relaxational dynamics approach may break down if a glassy dynamics is involved. It is expected that at lower frequencies and/or at large vortex displacement the assumptions of the class of models here adopted no longer hold. As an example, in thin YBCO films it was found that below $\sim\qty{5}{GHz}$ a crossover toward glassy scaling took place \cite{wu1995frequency}. However, the high frequency and short-range vortex dynamics is largely unaffected by the rich variety of thermodynamic configurations that exist in HTS \cite{kwok2016vortices}, although one should bear in mind that the obtained  vortex motion parameters should be intended as average, ``mean field'' values.

The full set of data for all vortex parameters at fixed temperatures and as functions of the magnetic field is reported in Figure \ref{fig_ref:param_H}, for sample \#2 (as demonstrated by the data of Section~\ref{sec:homogeneity}, the other samples behave almost identically). Figures \ref{fig_ref:eta_T}, \ref{fig_ref:kp_T} and \ref{fig_ref:param_T2} report the temperature dependence at fixed fields of the vortex parameters, $\eta, k_p, \chi$, respectively, and the comparison with data from literature. In the following subsections we discuss separately the physics arising from each of the vortex parameters.
\begin{figure}[!htbp]
	\centering
	\includegraphics[width=0.48\textwidth]{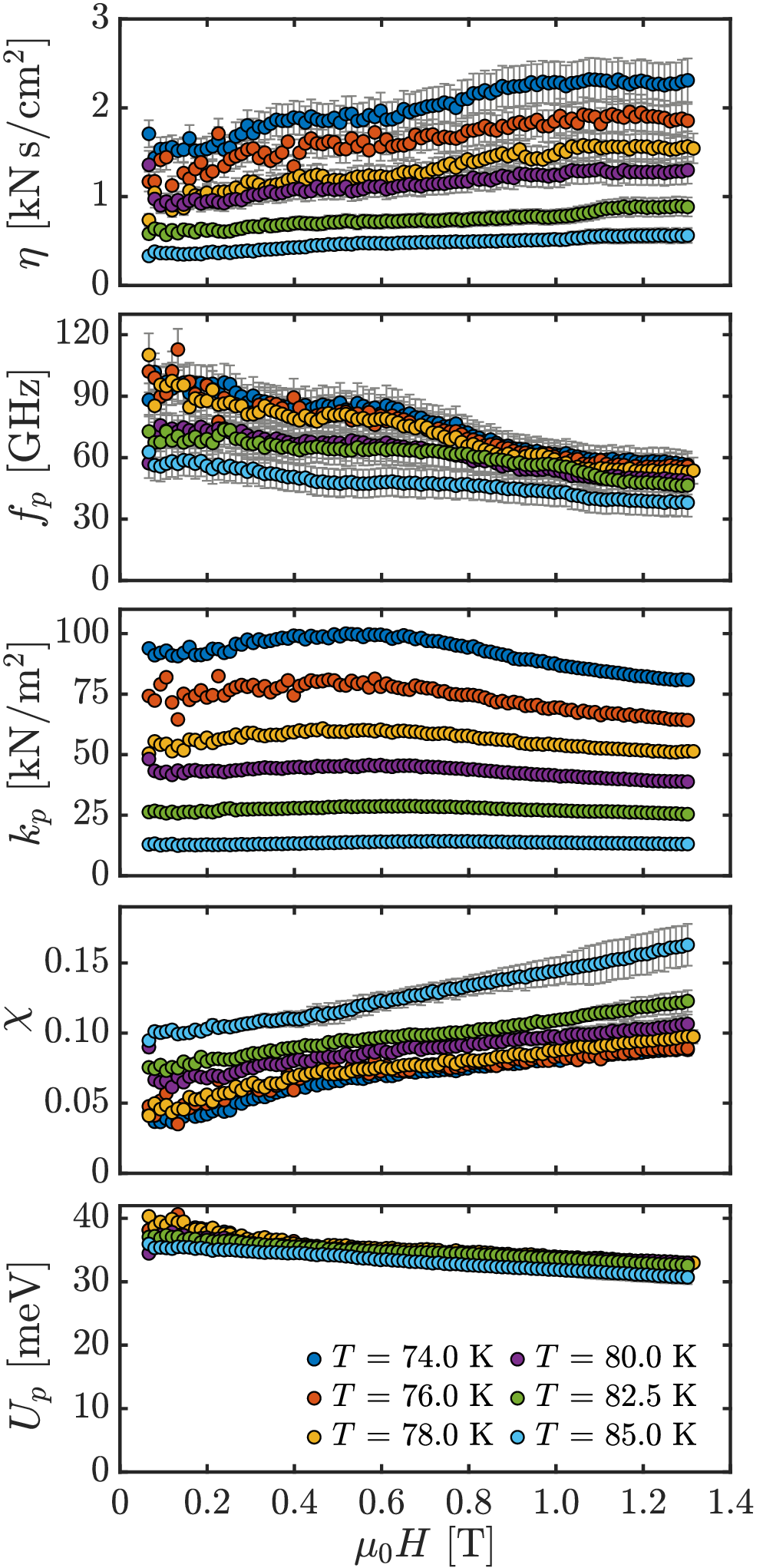}
	\caption{Magnetic field sweeps of the pinning parameters of ${\text{Sample}\;\#2}$ at fixed temperatures. Uncertainties are depicted in gray. When not visible, they are contained in the symbol size.}
	\label{fig_ref:param_H}
\end{figure}
%

\subsection{Vortex viscosity $\eta$}
\label{sec:eta}
We begin the discussion with $\eta$, that can be expressed as \cite{bardeen1965theory} 
\begin{equation}
\label{eq:eta_compl}
   \eta = n\pi\hbar\omega_{c2}\tau,
\end{equation}
with $\omega_{c2} =  eB_{c2}/m^*$ the cyclotron angular frequency for the upper critical field, $e$ the electron charge, $m^*$, $\tau$ and $n$ the charge carrier effective mass, scattering time and concentration, respectively. This model was developed in the hydrodynamic limit, that occurs when ${\omega_c\tau\ll1}$ and the quasiparticles energy states inside the vortex core are arranged in a continuum spectrum \cite{CAROLI1964307,okada2021electronic}. Conversely, as extensively discussed in \cite{blatter1994vortices,golosovsky1996high}, if ${\omega_{c2}\tau\gg1}$ the superclean limit is achieved and the quasiparticles energy excitation levels become {discrete \cite{CAROLI1964307}}. In general, Equation \ref{eq:eta_compl} remains valid across all regimes \cite{golosovsky1996high}, provided that $n$ and $\tau$ represent the local quasiparticle concentration and scattering time, respectively.

As shown in Equation~\ref{eq:eta_compl}, $\eta$ depends on the specific material properties, mainly through $\tau$ and $n$. Therefore, a comparison among the vortex viscosity of the industrial tapes and laboratory-grade samples can clarify the possible impact of the heavy addition of APCs to the REBCO microstructure. This is depicted in Figure~\ref{fig_ref:eta_T}, where $\eta$ (evaluated at $B=\qty{1}{\tesla}$) is reported for all the present samples together with data taken through similar microwave methods, at similar frequencies and magnetic fields, in \qty{350}{\nano\metre}  \cite{powell1998field} and \qty{1}{\micro\metre} \cite{Pambianchi_coplanarYBCO} YBCO epitaxial films, in clean YBCO single crystals \cite{tsuchiya2001electronic}, and in \qty{175}{\nano\metre} YBCO-coated conductors \cite{pompeo2019coated}. The REBCO tapes data are also fitted by the phenomenological expression
\begin{equation}
\label{eq:eta_T}
    \eta(T)=\eta(0)(1-t^2)/(1+t^2)
\end{equation}
proposed in \cite{golosovsky1996high}, showing a good quantitative agreement in the available temperature range with $\eta(0) = \qty{1.1e-6}{\newton\second/\metre}^2$.
Two aspects are noteworthy. First, as expected from the observation of the raw data of Figures \ref{fig_ref:tsw} and \ref{fig_ref:hsw}, the vortex viscosity in all tapes attains nearly identical values, as expected from the excellent homogeneity of the tapes properties. Second, and more important here, the values of $\eta$ are in agreement, or even exceed, the reported values in thin films \cite{powell1998field},\cite{Pambianchi_coplanarYBCO} and single crystals \cite{tsuchiya2001electronic}. Since $\eta$ is directly related to the quasiparticle scattering time in the vortex cores, see Equation \ref{eq:eta_compl}, this is an important result: the microscopic state of the second generation REBCO tapes is very robust against the introduction of a substantial amount of APCs, introduced in the HTS matrix to increase pinning. Indeed, it is well known that BZO nanorods and nanoparticles inclusions create mainly localized nanostrains that act as strong pinning centers (see the discussion of $k_p$ in Section~\ref{sec:kp}) \cite{puig2024impact,llordes2012nanoscale,maiorov2009synergetic}, at the same time minimizing the local interface disorder whence, presumably, an overall high crystalline order. 
\begin{figure}[!htbp]
	\centering
	\includegraphics[width=0.49\textwidth]{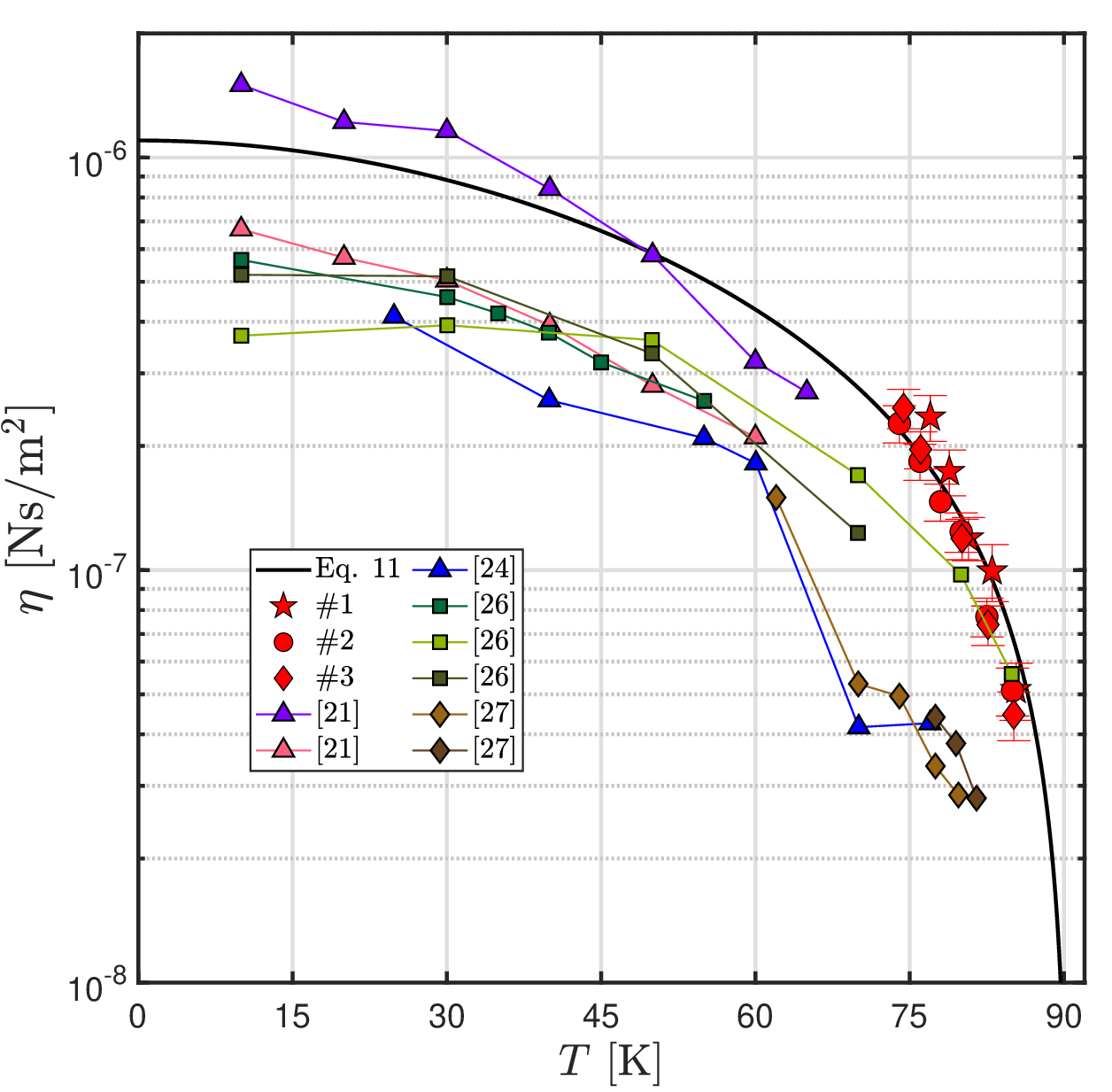}
        \caption{Comparison of the temperature dependence of the vortex viscosity $\eta$ at $1\,\unit{\tesla}$ among the industrial REBCO-coated tapes (red symbols) and several laboratory grade HTS samples (other colors: triangles for films, squares for single crystals and diamonds for coated conductors). Coloured lines are  guides for the eye. The black continuous line is a fit of the data in CCs with Equation~\ref{eq:eta_T}. Comparison data taken from \protect\cite{powell1998field,Pambianchi_coplanarYBCO,tsuchiya2001electronic,pompeo2019coated}), see details in text.}
	\label{fig_ref:eta_T}
\end{figure}
Further physical insights can be gained from  ${\omega_{c2}\tau}$ derived from $\eta$, which provide a window on the vortex core quasiparticle energy levels. To compute ${\omega_{c2}\tau}$ from $\eta$, we assume that the quasiparticles density $n$ is equal to the carrier density, approximately determined from the volume of the YBCO unit cell \cite{gupta1991order} and from the carrier doping per Cu plane as estimated from the doping-$T_c$ diagrams \cite{Grissonnanche_YBCO2014}. Indeed, assuming a slightly over-doped REBCO superconductor with ${T_c = 91\,\unit{\kelvin}}$, and thus a theoretical hole doping concentration per CuO plane of ${p\sim 0.18}$ \cite{Grissonnanche_YBCO2014}
\footnote{Note that in YBCO, for ${p\lesssim0.16}$, the hole doping concentration directly yields the carrier concentration involved in the superconducting process \cite{badoux2016change,nicholls2025doping}. This direct correspondence no longer applies at higher dopings \cite{nicholls2025doping}.}
, one obtains ${n\sim \qty{3.7e27}{\per\cubic\metre}}$ \cite{badoux2016change,nicholls2025doping}. The same procedure was followed for the literature data. In the considered $T$ and $H$ ranges, we found ${\omega_{c2}\tau\lesssim1}$ (see Figure~\ref{fig_ref:omegatau}), indicating that the vortex cores are in the moderately clean regime in all the samples here compared (coated conductors, films and single crystals) \cite{powell1998field,Pambianchi_coplanarYBCO,tsuchiya2001electronic,pompeo2019coated}. This result has been observed before, and similar values can be found in a large variety of cuprates or iron-based superconductors \cite{golosovsky1996high,okada2021electronic}.

\begin{figure}[!htbp]
	\centering
	\includegraphics[width=0.49\textwidth]{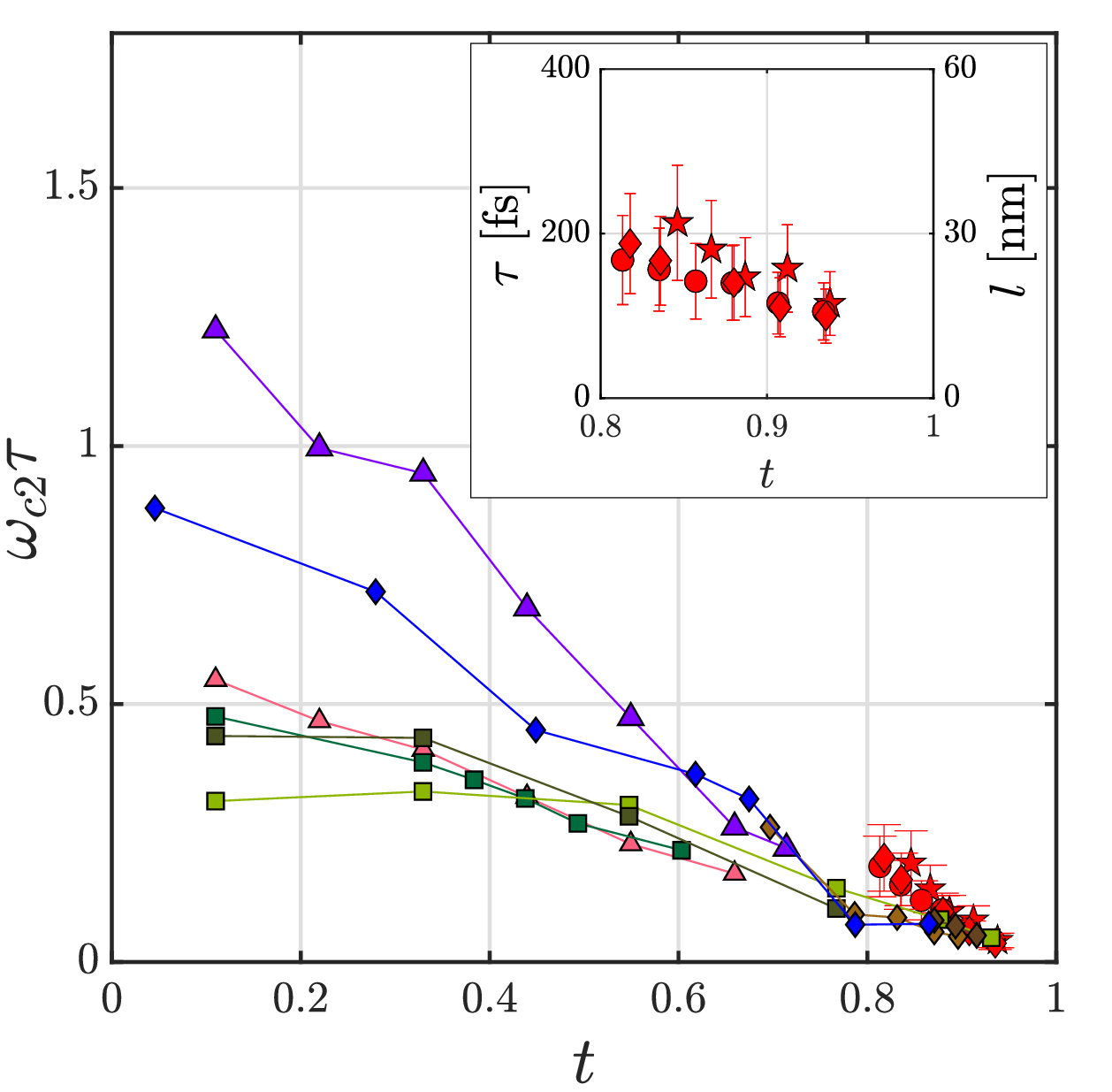}
        \caption{Main plot: $\omega_{c2}\tau$ vs temperature at the fixed magnetic field of $1\,\unit{\tesla}$ for all the samples investigated (same symbols of Figure \ref{fig_ref:eta_T}). Inset: quasiparticles scattering time $\tau$ and mean free path $l$ for the REBCO samples.}
	\label{fig_ref:omegatau}
\end{figure}

Absolute values for the scattering times $\tau$ can be extracted once $B_{c2}(T)$ is known. Exploiting the doping-$B_{c2}$ diagram from \cite{Grissonnanche_YBCO2014}, the estimated upper critical field for the present REBCO tapes is ${B_{c2}(0)\sim\qty{140}{\tesla}}$, yielding a Ginzburg-Landau coherence length ${\xi(0) = \sqrt{\Phi_0/(2\pi B_{c2}(0))} \approx1.5\,\unit{\nano\metre}}$. This $B_{c2}(0)$ value is in good agreement with pulsed magnetic field measurements on optimally doped single YBCO crystals \cite{sekitani2004upper}. Using the Maki-DeGennes-WHH model \cite{maki1964behavior,werthamer1966}, appropriate to YBCO \cite{sekitani2004upper}, this value of $B_{c2}(0)$ yields the slope at $T_c$ $i.e.$ ${|dB_{c2}/dT|_{T_c} = B_{c2}(0)/(0.693 \,T_c) \approx \qty{2.22}{\tesla\per\kelvin}}$, consistent with the evaluation obtained from Figure \ref{fig_ref:tsw}, ${|dB_{c2}/dT|_{T_c} = \qty{2.3(2)}{\tesla\per\kelvin}}$. By extrapolating $B_{c2}(T)$ at high temperatures with the WHH model \cite{maki1964behavior,werthamer1966} and assuming an effective mass of ${m^* \sim 4 m_e}$ \cite{varshney1996coherence,ramshaw2015quasiparticle}, with $m_e$ the free electron mass, the quasiparticles scattering time $\tau$ can be calculated. Moreover, resorting to the Fermi velocity $\qty{1.5e5}{m/s}$ taken from \cite{varshney1996coherence}, an estimation of the mean free path can be given. Results are plotted in the inset of Figure~\ref{fig_ref:omegatau}. It is noteworthy that the absolute values of the quasiparticle scattering time in the vortex core, as probed by the vortex viscosity and here reported in the inset of Figure~\ref{fig_ref:omegatau}, are in quantitative agreement with the values for $\tau$ in the Meissner state probed by microwave surface resistance in very high quality, optimally doped YBCO single crystals \cite{bonn1992evidence,bonn1993microwave}. {Quasiparticles mean free path values are also in excellent agreement with thermal Hall conductivity measurements performed in the same experimental conditions ($T,B$) on optimally doped YBCO single crystal \cite{altangerel2025thermal,zhang2001giant}.} This is again an indication that strong APCs, introduced for a completely different purpose (namely, increasing pinning), can increase the crystalline quality of the matrix through stress relaxation.
%

\subsection{Pinning constant $k_p$}
\label{sec:kp}
\begin{figure}[!htbp]
	\centering
	\includegraphics[width=0.49\textwidth]{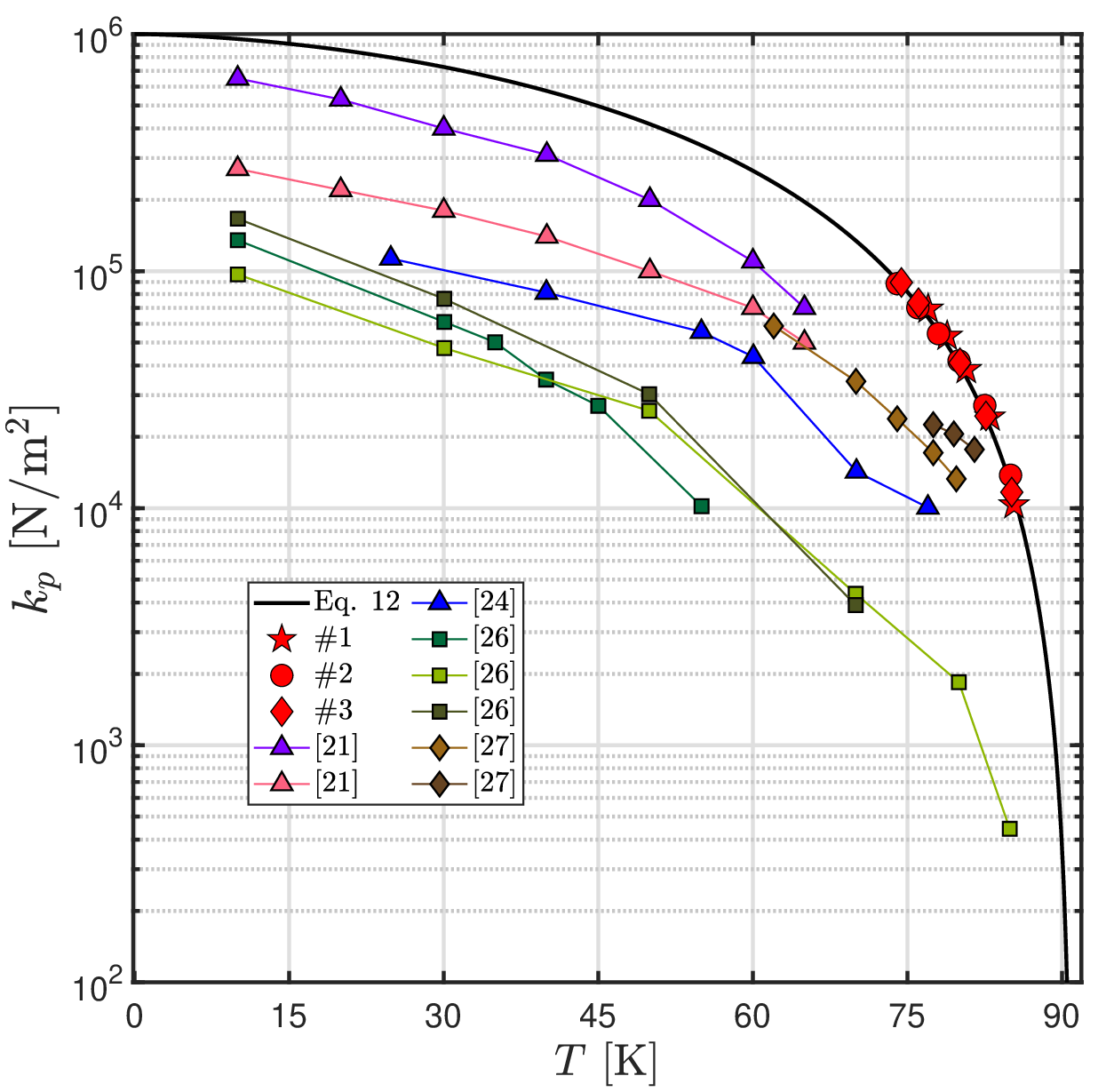}
        \caption{Temperature dependence of the pinning constant $k_p$ at $1\,\unit{\tesla}$ in our REBCO-coated tapes (red symbols) and several HTS samples (other colors: triangles for films, squares for single crystals and diamonds for coated conductors). Uncertainties are within the markers size. Colored lines are guides for the eye. The black line is Equation~\eqref{eq:kpM1}, fitted to our data with with ${k_p(0) = \qty{1.0e6}{\newton/\metre\squared}}$. Comparison data taken from \protect\cite{powell1998field,Pambianchi_coplanarYBCO,tsuchiya2001electronic,pompeo2019coated}.}
	\label{fig_ref:kp_T}
\end{figure}
Defects prominently impact pinning properties. The quantity of interest at microwaves is $k_p$, which is basically a measure of the steepness of the fluxons potential wells. Since the presence of artificial defects can enhance the strength of the restoring force, $k_p$ should be strongly dependent on the kind, size and density of the introduced defects, both in terms of absolute values and in terms of its field and temperature dependencies. Actually, as shown in Figure~\ref{fig_ref:param_H}, $k_p$ is almost constant (for $\mu_0 H\leq\qty{0.6}{T}$), with only a slight increase followed by a weak decrease at all $T$. Due to the basically featureless field dependence of $k_p$, we focus on the temperature dependence, sampling our data at \qty{1}{\tesla}. To gain insights about the impact of the defect landscape on pinning, a comparison of $k_p$ among tapes and samples of different origins, with various defect-induced pinning structures, is illustrated in Figure~\ref{fig_ref:kp_T}.
 
As expected, given the large concentration of APCs in the REBCO lattice structure (BZO nanorods and nanoparticles), the industrial tapes studied here clearly outperform all other samples within the investigated temperature and magnetic field ranges. In particular, the comparison with data taken in previous generation PLD YBCO tapes \cite{pompeo2019coated} make the technological improvement between the two generations of tapes apparent, showing an increase by a factor 3-4 at ${\sim75\,\unit{\kelvin}}$. The comparison with the high quality single crystals measured in \cite{tsuchiya2001electronic} yields useful information: even if $k_p$ is more than 20 times larger, $\eta$ is approximately the same, as shown in the previous Section. This further reinforces the statement that the introduced columnar or 3D defects that critically enhance the pinning strength do not reduce the quasiparticle scattering. Similar conclusions can be deduced by comparing the pinning constants of the REBCO tapes and the epitaxial films measured in \cite{powell1998field,Pambianchi_coplanarYBCO}.

The pinning regime probed at high frequency should not be confused with the familiar DC regime. As already discussed \cite{blatter1994vortices,kierfeld2004single}, $k_p$ measures the strength of the pinning force acting on vortices which make short range oscillations around their equilibrium positions. It is inherently a linear regime quantity, as it is obvious from the definition (it represents the elastic approximation of the vortex-defect potential). Moreover, since the pinning landscape is composed of very different pinning wells, the pinning energy $U_p$ probed at microwaves is an average of many different pinning energies, including very small pinning barriers (see the discussion in Section~\ref{sec:creep}). On general grounds, we expect that at microwaves the stronger the pinning, the more intense is the single vortex-single defect interaction. In fact, a comparative study of the critical current density $J_c$ and $k_p$ in YBCO films with BaZrO$_3$ nanorods as a function of the field orientation \cite{Pompeo_BaZO_Aniso} has shown that the caging effect sensed by vortex from other strongly pinned vortices in DC, is almost undetectable at microwaves, where single-vortex pinning is the main effect. This feature can be further investigated resorting to theoretical core pinning model proposed in \cite{golosovsky1996high,blatter1994vortices}. A simplified model for strong pinning by columnar defects assumes that each fluxon is anchored independently and its whole core sticks to an infinite long linear defect. By equating the elastic energy ${\sim k_p(t)\xi^2(t)/2}$ (given by the anchoring potential) to the condensation energy ${\sim B_c^2(t)\xi^2(t)/2\mu_0}$ (with ${B_c(t) = \Phi_0/\left(2\sqrt{2}\xi(t)\lambda(t,b)\right)}$ the thermodynamic critical field) required for the creation of a fluxon, modeled as a cylinder of radius ${\sim\xi}$, one gets
\begin{equation}
\label{eq:kpM1}
    k_p(t) = k_p(0)(1-t^2)(1-t^{1.52}),
\end{equation}
assuming the characteristic $\lambda$ temperature dependence of Equation \ref{eq:lambda}, while for $\xi$ the well known WHH polynomial approximation $\sim1-t^{1.52}$ \cite{godeke2006general} has been used.

The core pinning model of Equation \eqref{eq:kpM1} is capable of convincingly fit our experimental data, as shown by the black continuous line reported in Figure~\ref{fig_ref:kp_T}. Conversely, the $\delta T_c$ and $\delta l$ weak pinning models temperature trends found in \cite{blatter1994vortices} are unable to satisfactorily fit the data, as instead done in pristine YBCO thin films \cite{ghigo2026combined}. We can thus confirm that in the low field region, the highly oriented defect structure definitively plays a crucial role in anchoring the vortex cores. Nevertheless, we can not exclude that at higher magnetic fields other phenomena, like pinning thermal weakening, could become critical. 
%

\subsection{Pinning energy $U_p$} and creep factor $\chi$}
\label{sec:creep}
The last vortex parameters that will be discussed are the creep factor $\chi$ and the pinning energy $U_p$, reported in Figures \ref{fig_ref:param_H} and \ref{fig_ref:param_T2}, against the applied magnetic field and temperature, respectively.

As already mentioned (see Section \ref{sec:theory}), $\chi$ is a dimensionless parameter that represents the relevance of thermal fluxons jumps outside of the  pinning wells \cite{coffey1991unified,kierfeld2004single}. ${\chi = 0}$ represents no thermal activation, while ${\chi = 1}$ means that fluxons are completely free to move. $U_p$ is model-dependent \cite{pompeo2008reliable}. We here adopt the \text{Coffey-Clem} model \cite{coffey1991unified}, where
\begin{equation}
	U_p = 2k_BT\,I^{-1}_0\left(\chi^{-2}\right).
\end{equation}
As such, both $\chi$ and $U_p$ are a measure of the potential well effective height, in a complementary fashion to the steepness ($k_p$). 

Due to the totally different dynamics between DC and microwaves, we expect that different parts of the pinning landscape are probed. At microwaves, the microwave small current determines only a tiny tilt of the washboard potential, and the fluxons displacement is extremely small (${\sim \text{few}\,\unit{\angstrom}}$ \cite{powell1998field,silva2017vortices,ghigo2023vortex}). However, even few fluxons thermally activated affect the measured surface impedance: differently from DC, it is not necessary to set in motion entire portions of the vortex matter to have a detectable signal. Therefore, microwaves can probe those parts of the pinning landscape composed of small barriers. Figure \ref{fig_ref:param_T2} reports the data for $\chi$ and $U_p$ in our samples, and comparison with data as measured with microwave techniques in thin films \cite{wu1995frequency,powell1998field,ghigo2026combined,belk1996frequency}. The overall agreement is a manifestation of the common investigation into the very same phenomenon. The field dependence reported in Figure \ref{fig_ref:param_H} suggests that with increasing magnetic field, fluxons initially occupy the stronger pinning sites, progressively migrating toward weaker pinning sites thus giving an increasing average creep factor and a decreasing average pinning energy. 
%
\section{Application of the results to the calculation of $Z_s$ at different frequencies}
\label{sec:Zcalc}
\begin{figure}[!htbp]
	\centering
	\includegraphics[width=0.49\textwidth]{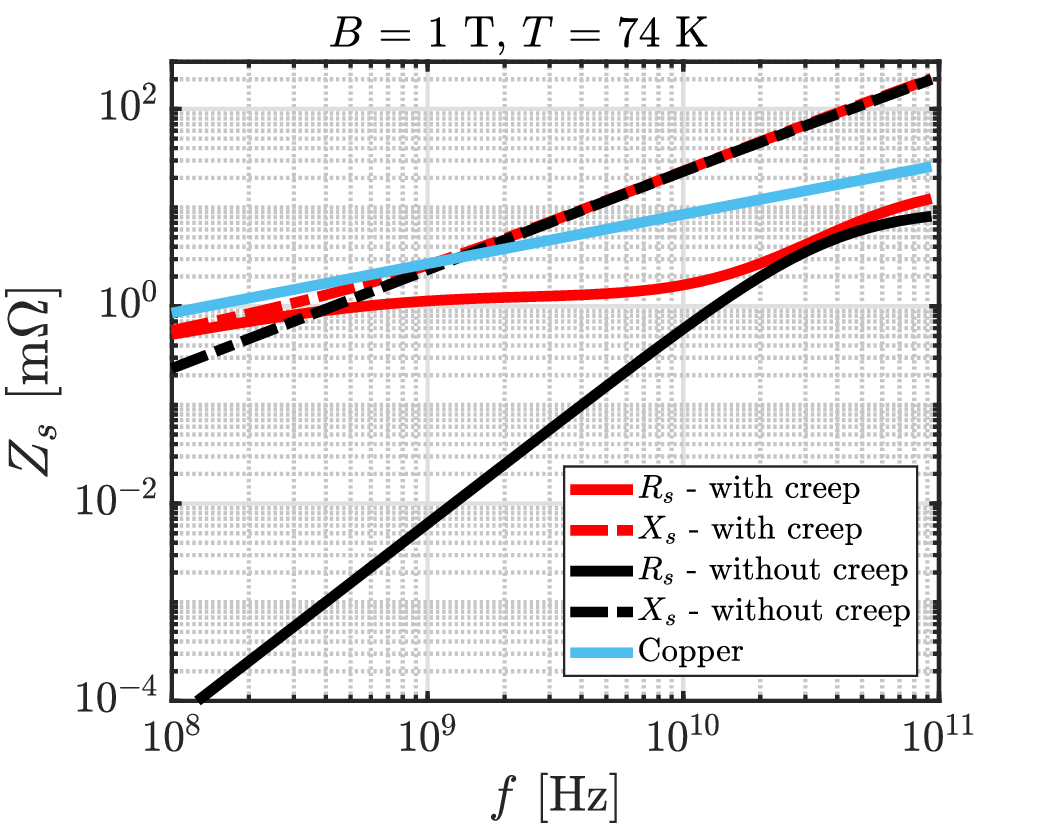}
        \caption{$Z_s$ frequency extrapolations at fixed temperature and magnetic field but calculated with different models: in red, including thermal fluctuations;, in black, neglecting thermal activation. The cyan line is the predicted behavior of copper (${R_{s,\text{Cu}}=X_{s,\text{Cu}}\propto f^{1/2}}$, ${\text{RRR}_{\text{Cu}} = 100}$ \protect\cite{Calatroni_Copper}).}
	\label{fig_ref:freq_extr}
\end{figure}
The derivation of all the vortex parameters allows, in principle, to calculate the surface impedance in different operating conditions, $e.g.$ at different frequencies. This is a typical procedure in microwave applications (not necessarily with superconductors), where the data for the surface resistance are often reported at the standard value of \qty{10}{GHz}. When so doing, it is essential that all relevant effects are included. If the superconductor is operated at low enough temperatures, usually thermal excitations can be neglected ($\chi=0$) in both the data analysis and the calculations. Nevertheless, in HTS this assumption needs to be carefully justified. As an example, in pristine YBCO ${\chi(T = \qty{25}{\kelvin},B = \qty{1}{\tesla}) \sim 0.01}$ was found \cite{ghigo2026combined}. Indeed, as extensively discussed in \cite{Gurevich_HTS_fluctuations,kierfeld2004single}, the cuprate highly-anisotropic unit cell (YBCO anisotropy coefficient ${\gamma \approx 6}$ \cite{A_K_Saxena_book}) and the small coherence length (${\xi \approx 1.5\,\unit{\nano\metre}}$), lead to amplified thermal fluctuations, more effective at higher temperatures.

In general, it is not possible to establish a clear threshold below which $\chi$ can be ignored. This becomes crucial when the aforementioned physical models of Equations \ref{eq:rho_full}, \ref{Zs_rad} and \ref{cc_equation} are used to predict the frequency dependence of $Z_s$. An example is reported in Figure~\ref{fig_ref:freq_extr}, where $Z_s$ is reconstructed at lower frequencies and compared to a typical $R_s$ in copper (High conductivity copper Cu-OFE, standardized as UNS Cu10100, with a residual resistivity ratio of \mbox{RRR$\;\approx100$} \cite{Calatroni_Copper}). We use the parameters here measured to calculate $Z_s$ at $T=\qty{74}{\kelvin}$ and $\mu_0 H = \qty{1}{\tesla}$. The results are reported in Figure \ref{fig_ref:freq_extr} as red lines. It is immediately seen that $R_s$ in REBCO CCs is significantly smaller than in Cu at high frequency, while the calculated $R_s$ approaches the value of $R_s$ in Cu below \qty{0.5}{GHz}. On qualitative grounds, it is seen that the frequency dependence of $R_s$ in the mixed state approaches that of a normal metal (the red line approaches the cyan line) at low frequency. This is an effect of thermal activation, that frees fluxons that dissipate. This is clearly a relevant input for any RF and microwave applications operating in dc magnetic fields. Although we  expect that the relevance of thermal activation reduces at lower temperatures (but increases at higher fields), neglecting the thermal contribution altogether can bring to estimates far from effective values. It is instructive to highlight that, should the thermal effects be neglected in the analysis, the following calculations would be different by orders of magnitude. We have re-analysed our data assuming ${\chi=0}$, thus extracting a different set of pinning parameters, and we have calculated $Z_s$ with this set of parameters, reported in Figure \ref{fig_ref:freq_extr} with black lines. As it can be seen, neglecting altogether the thermal effects one would be brought to the conclusion that at low frequencies $R_s$ would be two orders of magnitude below that of Cu, an incorrect conclusion. It appears that thermal activation, albeit small (small $\chi$ values), is the ultimate limit to RF performances of HTS in external magnetic fields.
 
Obviously, if the temperature is lowered ($e.g.$~to ${50\,\unit{\kelvin}}$), an approximately exponential decrease of $\chi$ is expected (as measured in \cite{ghigo2026combined}), while copper resistivity only linearly decreases in temperature, so that lower $T$ can improve the performance of REBCO relatively to copper. 

Another important point must be stressed concerning the frequency range of applicability of all the mean field models. Indeed, as wide-band microwave measurements have shown \cite{wu1995frequency}, at $f \sim \qty{5}{\giga\hertz}$, ${B=\qty{0.4}{\tesla}}$ and $T \approx\qty{80}{\kelvin}$ a marked change of vortex dynamics occurs in YBCO, from an effective single/isolated vortex to a glass-like dynamics. Thus, it could be necessary to adapt, extend or even totally replace the mean field models in the interpretation of $Z_s$ measurements. 

In conclusion, while for frequencies above \qty{10}{GHz} one can safely calculate $Z_s$ on the basis of the vortex parameters measured at fixed frequencies, including flux creep, below that frequency only direct measurements at the field, temperature and frequency of interest are sufficiently reliable, since no predictive models for the glassy state exist. Mean field models can give only an upper limit.
%
%
%
\section{Conclusions}
\label{sec:conc}
We have presented an extensive experimental investigation of the mixed state microwave surface impedance of commercial REBCO CCs after removal of the metallic protective layers, aiming on one side at establishing the suitability of CCs for microwave applications in high magnetic fields, and on another side for clarifying the physics of the vortex state as compared to supposedly cleaner materials such as thin films and single crystals. From the microwave measurements, it was possible to ascertain the excellent homogeneity of the tapes electrical transport properties. We extracted the vortex motion parameters with a non-linear least mean square fit, with particular care to the assessment of the role of thermal fluctuation effects. It emerged that the REBCO microscopic properties in these tapes are almost identical to those of single crystals, highlighting the MOCVD deposition technique quality and reliability. The comparisons also revealed superb vortex pinning properties, a signature of significant technological progress towards achieving low dissipation tapes. Both features confirmed that the high potential of $\text{REBCO-coated}$ conductor technology is retained even if the tapes are mechanically processed, thus making the possibility of being applied in large-scale applications increasingly realistic. Although thermal fluctuations could play a dominant role, high magnetic field measurements at low temperature are mandatory to ultimately confirm  superior superconducting properties.
\appendix
\section*{Appendix: systematic effects}
\label{AppendiceA}
\begin{figure}
	\centering
	\includegraphics[width = 0.49\textwidth]{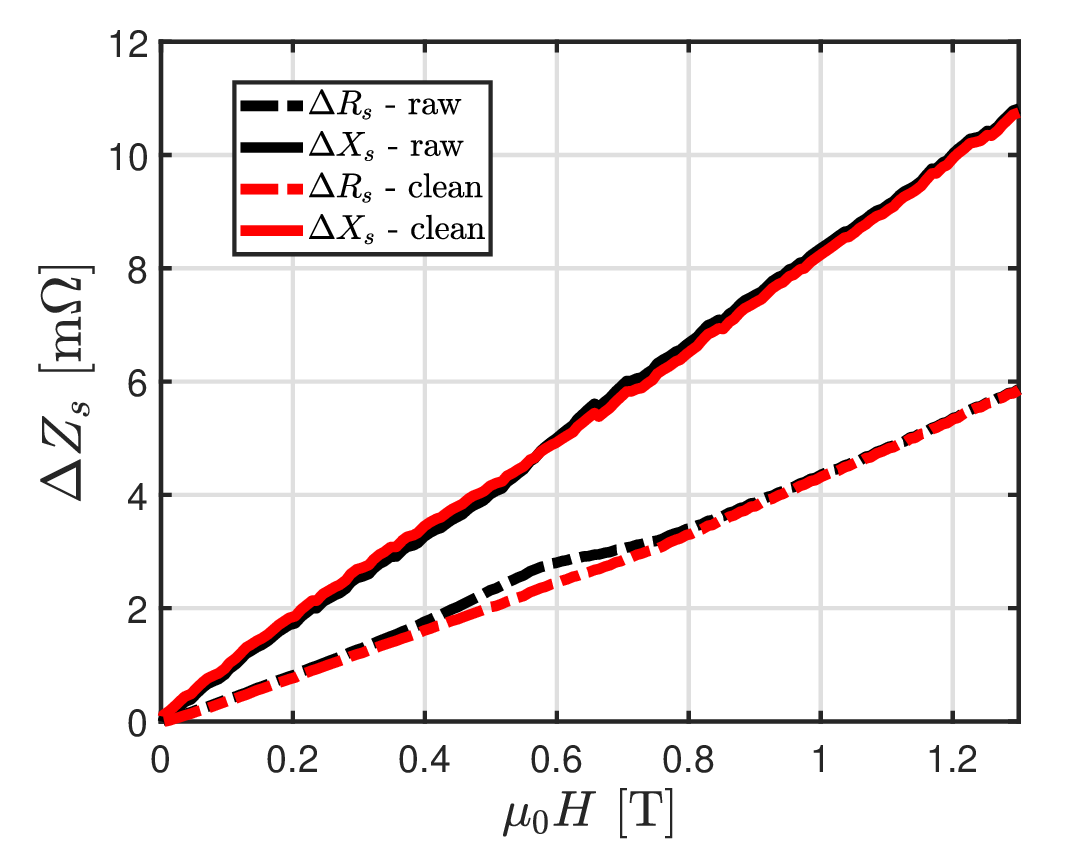}
	\caption{Example of the cleaning procedure: In black the magnetic field sweep of the raw $\Delta R_s$ and $\Delta X_s$ of ${\text{Sample}\;\#1}$ at ${80.0\,\unit{\kelvin}}$ for the TE$_{011}$ mode, while in red the processed data.}
	\label{fig:rimozione}
\end{figure}
As shown in Figure~\ref{fig:rimozione}, there is a systematic artifact overlapped to the magnetic field sweeps: when the applied field reaches a critical value $B^\star$, different for each frequency $f^\star = f_{011}$ or $f_{021}$, the REBCO $Z_s$ is noticeably perturbed. By looking at the ratio $f^\star/B^\star$, found to be constant at both measuring frequencies, and considering the characteristic resonant line shape (evidenced by the distinct profiles of $R_s$ and $X_s$), it was possible to identify an electron paramagnetic resonance (EPR) signal. This EPR signature is likely caused by the presence of trace paramagnetic impurities inside the sapphire crystal utilized to load the resonator. Due to the Zeeman effect \cite{grosso2013solid,kittel2018introduction}, an applied external magnetic field can lift the electron spin degeneracy of the unpaired electrons of the external orbitals of the impurities, creating two different energy levels (spin up and down configurations). Thus, an energy gap $\Delta E$, that depends on the applied field strength \cite{mcmillan1968electron}, manifests and, for two-energy-level systems, leads to the absorption of microwave radiation at the frequency $f^\star$ following the law
\begin{equation}\label{EPR}
    \Delta E = hf^\star = g\mu_BB^\star, 
\end{equation}
with $\mu_B$ the Bohr magneton and $g$ the electron $g\text{-factor}$ (usually referred as Landé $g\text{-factor}$). 
\par
As reported in \cite{mcmillan1968electron}, in isotropic EPR resonances the signal can be modeled with the standard Lorentzian equation
\begin{equation}
    L(B) = \frac{A}{1 + \text{i}2Q^\star\left(\frac{B - B^\star}{B^\star}\right)},
\end{equation}
being $A$, $Q^\star$ and $B^\star$ the amplitude, the quality factor and the central field of the EPR Lorentzian resonance. For the purpose of this work these anomalies were treated as systematic effects and were removed from the measurements. In order to do that, the $Z_s(B)$ data were fitted using the model reported in Equation \ref{EPR} and, as shown in Figure~\ref{fig:rimozione}, subtracted away. This effect was present on every magnetic field sweep measure performed. 

A second spurious effect came from the occasional He-gas pressure oscillations during measurements. Although the temperature stayed constant, such effects were specifically detected on the resonance frequency for the TE$_{021}$ mode, that has a significant part of the electromagnetic energy stored outside of the sapphire dielectric puck \cite{kajfez1986,kobayashi1980,torokhtii2023concept} and it is thus sensitive to the pressure in the resonator chamber. We could track oscillations in the N$_2$ gas pressure to oscillations and increased noise in the resonant frequency $f_{r,021}$. This effect was non detectable on the losses ($Q$) and on $f_{r,011}$. Since for the evaluation of the vortex parameters only three independent curves are needed, we  decided to follow a consistent data analysis procedure: we used $\Delta R_s(f_{r,011}),\; \Delta R_s(f_{r,021}),\; \Delta X_s(f_{r,011})$ for all vortex parameters shown and discussed in this paper, and we checked that the results were consistent with those obtained with all four curves (although the latter were affected by larger noise). As a final remark, this effect is a warning for accurate checking of the response of resonant devices to external influence quantities that may affect the response differently, depending on the electromagnetic mode.
%

\section*{Acknowledgements}
Work partially supported by the FCC collaboration under Memorandum of Understanding Addendum FCC-GOV-CC-0208 (KE4947/ATS) and FCC-GOV-CC-0218 (KE5084/ATS), and by INFN CSN5 national project ``SuperMAD". Authors also acknowledge funding from the Spanish funding
CEX2023-001263-S, PID2025-170440OB-100, COST Action SUPERQUMAP (CA21144), HORIZON-INFRA-2025-01-TECH-02-
EPITA-101290927 and Darkquantum: ERC-2023-SyG-101118911 DARKQUANTUM.

\section*{Authors contributions}
\textbf{A$.$ M$.$:} Conceptualization, Data Curation, Formal analysis, Investigation, Validation, Visualization, Writing -- original draft.
\textbf{A$.$ A$.$:} Data Curation, Investigation, Validation, Writing -- review \& editing.
\textbf{I$.$ A$.$:} Resources.
\textbf{S$.$ C$.$:} Conceptualization, Funding Acquisition, Writing -- review \& editing.
\textbf{T$.$ P$.$:} Resources, Writing -- review \& editing.
\textbf{J$.$ G$.$:} Resources.
\textbf{E$.$ S$.$:} Conceptualization, Funding Acquisition, Resources, Supervision, Validation, Writing -- original draft, Writing -- review \& editing.
\textbf{K$.$ T$.$:} Data Curation, Investigation, Resources, Validation, Writing -- review \& editing.
\textbf{P$.$ V$.$ G$.$:} Writing -- review \& editing.
\textbf{N$.$ P$.$:} Conceptualization, Funding Acquisition, Resources, Supervision, Validation, Writing -- original draft, Writing -- review \& editing.

%
\bibliography{Ref}

@article{Calatroni2016HTSCF,
author={Calatroni, Sergio},
journal={IEEE Trans. Appl. Supercond.}, 
title={\text{HTS} Coatings for Impedance Reduction in Particle Accelerators: Case Study for the \text{FCC} at \text{CERN}},
year={2016},
volume={26},
number={3},
pages={1-4},
doi={10.1109/TASC.2016.2520079}
}

@article{AnlageLambdaYBCO,
	title={Magnetic penetration depth measurements in cuprate superconductors},
	author={Anlage, Steven M. and Wu, Dong-Ho},
	journal={J. Supercond.},
	year={1992},
	volume={5},
	pages={395-402},
	url={https://doi.org/10.1007/BF00618140}
}

@article{wu1995frequency,
  title = {Frequency and Field Variation of Vortex Dynamics in \text{YBa$_2$Cu$_3$O$_{7-\delta}$}},
  author = {Wu, Dong Ho and Booth, J. C. and Anlage, Steven M.},
  journal={Phys. Rev. Lett.},
  volume = {75},
  number = {3},
  pages = {525--528},
  year = {1995},
  publisher = {American Physical Society},
  doi = {10.1103/PhysRevLett.75.525},
  url = {https://link.aps.org/doi/10.1103/PhysRevLett.75.525}
}

@article{Gurevich_HTS_fluctuations,
	author = {Gurevich, Alex},
	title = {Challenges and Opportunities for Applications of Unconventional Superconductors}, 
	journal= {Annu. Rev. Condens. Matter Phys.},
	year = {2014},
	volume = {5},
	pages = {35-56},
	url = {https://www.annualreviews.org/content/journals/10.1146/annurev-conmatphys-031113-133822},
	publisher = {Annual Reviews},
}

@article{golm2022thin,
  title={Thin film (high temperature) superconducting radiofrequency cavities for the search of axion dark matter},
  author={Golm, Jessica and Cuendis, S Arguedas and Calatroni, Sergio and Cogollos, C and D{\"o}brich, B and Gallego, Juan Daniel and Barcel{\'o}, JM Garc{\'\i}a and Granados, Xavier and Gutierrez, J and Irastorza, Igor G and others},
  journal={IEEE Trans. Appl. Supercond.},
  volume={32},
  number={4, art. id 1500605},
  year={2022},
  publisher={IEEE}
}

@article{coffey1991unified,
  title={Unified theory of effects of vortex pinning and flux creep upon the rf surface impedance of type-{II} superconductors},
  author={Coffey, Mark W and Clem, John R},
  journal={Phys. Rev. Lett.},
  volume={67},
  number={3},
  pages={386},
  year={1991},
  publisher={APS}
}

@article{gittleman1966radio,
  title={Radio-frequency resistance in the mixed state for subcritical currents},
  author={Gittleman, Jonathan I and Rosenblum, Bruce},
  journal={Phys. Rev. Lett.},
  volume={16},
  number={17},
  pages={734},
  year={1966},
  publisher={APS}
}

@article{coffey1992theory,
  title={Theory of high-frequency linear response of isotropic \text{type-II} superconductors in the mixed state},
  author={Coffey, Mark W and Clem, John R},
  journal={Phys. Rev. B},
  volume={46},
  number={18},
  pages={11757},
  year={1992},
  publisher={APS}
}

@article{pompeo2021method,
  title={A method based on a dual frequency resonator to estimate physical parameters of superconductors from surface impedance measurements in a magnetic field},
  author={Pompeo, Nicola and Torokhtii, Kostiantyn and Alimenti, Andrea and Silva, Enrico},
  journal={Measurement},
  volume={184},
  pages={109937},
  year={2021},
  publisher={Elsevier}
}

@article{alimenti2019challenging,
  title={Challenging microwave resonant measurement techniques for conducting material characterization},
  author={Alimenti, Andrea and Torokhtii, Kostiantyn and Silva, Enrico and Pompeo, Nicola},
  journal={Meas. Sci. Technol.},
  volume={30},
  number={6},
  pages={065601},
  year={2019},
  publisher={IOP Publishing}
}

@article{golosovsky1996high,
  title={High-frequency vortex dynamics in \text{YBa$_2$Cu$_3$O$_7$}},
  author={Golosovsky, M and Tsindlekht, M and Davidov, D},
  journal={Supercond. Sci. Technol.},
  volume={9},
  number={1},
  pages={1},
  year={1996},
  publisher={IOP Publishing}
}

@article{krkotic2022evaluation,
  title={Evaluation of the nonlinear surface resistance of {REBCO coated conductors for their use in the FCC-hh beam screen}},
  author={Krkoti{\'c}, Patrick and Romanov, Artur and Tagdulang, Nikki and Telles, Guilherme and Puig, T and Gutierrez, J and Granados, Xavier and Calatroni, Sergio and P{\'e}rez, Francis and Pont, M and others},
  journal={Supercond. Sci. Technol.},
  volume={35},
  number={2},
  pages={025015},
  year={2022},
  publisher={IOP Publishing}
}

@article{romanov2020high,
  title={High frequency response of thick {REBCO coated conductors in the framework of the FCC study}},
  author={Romanov, Artur and Krkoti{\'c}, Patrick and Telles, Guilherme and O’Callaghan, Joan and Pont, Montse and Perez, Francis and Granados, Xavier and Calatroni, Sergio and Puig, Teresa and Gutierrez, Joffre},
  journal={Sci. Rep.},
  volume={10},
  number={1},
  pages={12325},
  year={2020},
  publisher={Nature Publishing Group UK London}
}

@article{fcc2019fcc,
  title={{FCC} Physics Opportunities: \text{F}uture \text{C}ircular \text{C}ollider Conceptual Design Report Volume 1},
  author={{FCC collaboration}},
  journal={Eur. Phys. J. C},
  volume={79},
  number={6},
  pages={474},
  year={2019},
  publisher={Springer New York}
}

@article{calatroni2021high,
  title={High-Temperature Superconductor Coatings for Beam Impedance Reduction in Particle Colliders: Nonlinear Effects},
  author={Calatroni, Sergio and Vaglio, Ruggero},
  journal={IEEE Trans. Appl. Supercond.},
  volume={31},
  number={3, art. id 3500208},
    year={2021},
  publisher={IEEE}
}

@article{pompeo2008reliable,
  title={Reliable determination of vortex parameters from measurements of the microwave complex resistivity},
  author={Pompeo, N and Silva, E},
  journal={Phys. Rev. B},
  volume={78},
  number={9},
  pages={094503},
  year={2008},
  publisher={APS}
}

@article{belk1996frequency,
  title={Frequency and temperature dependence of the microwave surface impedance of {YBa$_2$Cu$_3$O$_{7- \delta}$} thin films in a dc magnetic field: Investigation of vortex dynamics},
  author={Belk, Nathan and Oates, DE and Feld, DA and Dresselhaus, G and Dresselhaus, MS},
  journal={Phys. Rev. B},
  volume={53},
  number={6},
  pages={3459},
  year={1996},
  publisher={APS}
}

@article{powell1998field,
  title={Field, temperature, and frequency dependence of the surface impedance of {YBa$_2$Cu$_3$O$_7$} thin films},
  author={Powell, JR and Porch, A and Humphreys, RG and Wellh{\"o}fer, F and Lancaster, MJ and Gough, CE},
  journal={Phys. Rev. B},
  volume={57},
  number={9},
  pages={5474},
  year={1998},
  publisher={APS}
}

@book{chen2004microwave,
  title={Microwave Electronics: Measurement and Materials Characterization},
  author={Chen, L.F. and Ong, C.K. and Neo, C.P. and Varadan, V.V. and Varadan, V.K.},
  isbn={9780470020456},
  doi={doi/10.1002/0470020466},
  url={https://books.google.it/books?id=1vmUdUXlBNIC},
  year={2004},
  publisher = {John Wiley $\&$ Sons, Ltd},
  address = {Chichester},
  edition={1}
}

@article{kwok2016vortices,
  title={Vortices in high-performance high-temperature superconductors},
  author={Kwok, Wai-Kwong and Welp, Ulrich and Glatz, Andreas and Koshelev, Alexei E and Kihlstrom, Karen J and Crabtree, George W},
  journal={Rep. Prog. Phys.},
  volume={79},
  number={11},
  pages={116501},
  year={2016},
  publisher={IOP Publishing}
}

@misc{SUPERPOWER,
  author = {{SuperPower Inc.}},
  title = {2{G} {HTS} {W}ire {S}pecification},  
  howpublished = {\url{https://www.superpower-inc.com/specification.aspx}},
  note = {Accessed: 2026-06},
  year = {2026}
}

@article{Mazierska_Precise,
author = {Leong, Kenneth and Mazierska, Janina},
year = {2002},
title = {Precise measurements of the \text{Q} factor of dielectric resonators in the transmission mode - Accounting for noise, crosstalk, delay of uncalibrated lines, coupling loss, and coupling reactance},
volume={50},
number={9},
pages={2115-2127},
journal = {IEEE Trans. Microw. Theory Tech.},
doi = {10.1109/TMTT.2002.802324}
}

@ARTICLE{HakkiColeman1960,
  author={Hakki, B.W. and Coleman, P.D.},
  journal={IEEE Trans. Microw. Theory Tech.}, 
  title={A Dielectric Resonator Method of Measuring Inductive Capacities in the Millimeter Range}, 
  year={1960},
  volume={8},
  number={4},
  pages={402-410},
  doi={10.1109/TMTT.1960.1124749}
}

@article{bardeen1965theory,
  title={Theory of the motion of vortices in superconductors},
  author={Bardeen, John and Stephen, MJ},
  journal={Phys. Rev.},
  volume={140},
  number={4A},
  pages={A1197},
  year={1965},
  publisher={APS}
}

@article{Kopnin_2002,
doi = {10.1088/0034-4885/65/11/202},
year = {2002},
volume = {65},
number = {11},
pages = {1633},
author = {N B Kopnin},
title = {Vortex dynamics and mutual friction in superconductors and Fermi superfluids},
journal = {Rep. Prog. Phys.},
}

@book{Kajfezdarko_Qfactor,
  title={Q factor measurements using \text{M}atlab®},
  isbn={9781608071616},
  author={Kajfez, Darko},
  year={2011},
  address={Norwood},
  publisher={Artech house},
  url = {https://uk.artechhouse.com/Q-Factor-Measurements-in-MATLAB-P1389.aspx},
  edition={1}
 }

@article{maeda2005microwave,
  title={Microwave conductivities of high-{T\textsubscript{c}} oxide superconductors and related materials},
  author={Maeda, A and Kitano, H and Inoue, R},
  journal={J. Phys.: Cond. Mat.},
  volume={17},
  number={4},
  pages={R143},
  year={2005},
  publisher={IOP Publishing}
}

@article{tsuchiya2001electronic,
  title={Electronic state of vortices in {YBa$_2$Cu$_3$O$_y$} investigated by complex surface impedance measurements},
  author={Tsuchiya, Yoshishige and Iwaya, Katsuya and Kinoshita, Kentarou and Hanaguri, Tetsuo and Kitano, Haruhisa and Maeda, Atsutaka and Shibata, Kenji and Nishizaki, Terukazu and Kobayashi, Norio},
  journal={Phys. Rev. B},
  volume={63},
  number={18},
  pages={184517},
  year={2001},
  publisher={APS}
}

@article{pompeo2019coated,
  title={Vortex pinning and flux flow microwave studies of coated conductors},
  author={Pompeo, Nicola and Torokhtii, Kostiantyn and Alimenti, Andrea and Mancini, Antonella and Celentano, Giuseppe and Silva, Enrico},
  journal={IEEE Trans. Appl. Supercond.},
  volume={29},
  number={5},
  pages={1--5},
  year={2019},
  publisher={IEEE}
}

@article{torokhtii2016coated,
  title={Measurement of Vortex Pinning in \text{YBCO} and \text{YBCO/BZO} Coated Conductors Using a Microwave Technique},
  author={Torokhtii, Kostiantyn and Pompeo, Nicola and Rizzo, Francesco and Augieri, Andrea and Celentano, Giuseppe and Mancini, Antonella and Silva, Enrico},
  journal={IEEE Trans. Appl. Supercond.},
  volume={26},
  number={3},
  pages={1--5},
  year={2016},
  publisher={IEEE}
}

@article{pompeo2018coated,
  title={Extraction of the Complex Resistivity and Pinning Parameters from Microwave Surface Impedance Measurements of Coated Conductors},
  author={Pompeo, Nicola and Torokhtii, Kostiantyn and Silva, Enrico},
  journal={IEEE Trans. Appl. Supercond.},
  volume={28},
  number={4},
  pages={1--5},
  year={2018},
  publisher={IEEE}
}

@book{A_K_Saxena_book,
publisher = {Springer},
series = {Springer series in materials science, 125},
title = {High-temperature superconductors},
year = {2012},
author = {Saxena, A. K.},
address = {Heidelberg},
doi={10.1007/978-3-642-28481-6},
isbn = {978-3-642-28480-9},
edition={2}
}

@book{mcmillan1968electron,
  title={Electron Paramagnetism},
  author={McMillan, J.A.},
  publisher = {Reinhold Book Corp},
  url={https://books.google.it/books?id=J05urhD80CkC},
  year={1968},
  address={New York},
  edition={1}
}

@book{kittel2018introduction,
  title={Introduction to solid state physics},
  author={Kittel, Charles and McEuen, Paul},
  year={2018},
  publisher={John Wiley $\&$ Sons},
  address={Croydon},
  edition={Global}
}

@book{grosso2013solid,
  title={Solid state physics},
  author={Grosso, Giuseppe and Parravicini, Giuseppe Pastori},
  year={2014},
  publisher={Academic press},
  edition={2},
  isbn={978-0-12-385030-0},
  address={Oxford}
  
}

@article{torokhtii2020estimation,
	title={Estimation of microwave resonant measurements uncertainty from uncalibrated data},
	author={Torokhtii, Kostiantyn and Alimenti, Andrea and Pompeo, Nicola and Silva, Enrico},
	journal={Acta IMEKO},
	volume={9},
	number={3},
	pages={47--52},
	year={2020}
}

@article{Telles_2023,
	doi = {10.1088/1361-6668/ac97c9},
	url = {https://dx.doi.org/10.1088/1361-6668/ac97c9},
	year = {2023},
	publisher = {IOP Publishing},
	volume = {36},
	number = {4},
	pages = {045001},
	author = {G T Telles and A Romanov and S Calatroni and X Granados and T Puig and J Gutierrez},
	title = {Field quality and surface resistance studies of a superconducting {RE$_2$Cu$_3$O$_{7-x}$-Cu} hybrid coating for the \text{FCC} beam screen},
	journal = {Supercond. Sci. Technol.},
}

@article{Nikki_HybridBS,
	doi = {10.1140/epjp/s13360-024-05872-y},
	url = {https://doi.org/10.1140/epjp/s13360-024-05872-y},
	year = {2024},
	journal = {Eur. Phys. J. Plus},
	volume = {139},
	number = {1073},
	author = {Tagdulang, Nikki and Günzel, Thomas and Krkotić, Patrick and Calatroni, Sergio and O’Callaghan, Juan Manuel and Pont, Montse},
	title = {Impact of a hybrid coating \text{REBCO-CC-Cu} to the resistive wall beam impedance of the \text{FCC-hh} beam screen},
}

@article{Pompeo_BaZO_Aniso,
	author = {Pompeo, N. and Augieri, A. and Torokhtii, K. and Galluzzi, V. and Celentano, G. and Silva, E.},
	title = {Anisotropy and directional pinning in {YBa$_2$Cu$_3$O$_{7-x}$} with  {BaZrO$_3$} nanorods},
	journal = {Appl. Phys. Lett.},
	volume = {103},
	number = {},
	pages = {022603},
	year = {2013},
	month = {},
	doi = {10.1063/1.4813405},
	url = {https://doi.org/10.1063/1.4813405},
	eprint = {},
	}

@article{Grissonnanche_YBCO2014,
	title={Direct measurement of the upper critical field in cuprate superconductors},
	author={Grissonnanche, G and Cyr-Choini{\`e}re, O and Lalibert{\'e}, Fs and Ren{\'e} de Cotret, S and Juneau-Fecteau, A and Dufour-Beaus{\'e}jour, S and Delage, M-E and LeBoeuf, D and Chang, J and Ramshaw, BJ and others},
	journal={Nat. Commun.},
	volume={5},
	number={1},
	pages={3280},
	year={2014},
	publisher={Nature Publishing Group UK London}
	}

@article{kierfeld2004single,
	title={Single-vortex fluctuations in layered superconductors: Electromagnetic coupling and crossover to strong pinning},
	author={Kierfeld, Jan},
	journal={Phys. Rev. B},
	volume={69},
	number={14},
	pages={144513},
	year={2004},
	publisher={APS}
}

@article{Pambianchi_coplanarYBCO,
	author={Pambianchi, M.S. and Wu, D.H. and Ganapathi, L. and Anlage, S.M.},
	journal={IEEE Trans. Appl. Supercond.}, 
	title={\text{DC} magnetic field dependence of the surface impedance in superconducting parallel plate transmission line resonators}, 
	year={1993},
	volume={3},
	number={1},
	pages={2774-2777},
	doi={10.1109/77.233506}}

@book{tinkham1996introduction,
		title={Introduction to superconductivity},
		author={Tinkham, Michael},
		year={1996},
		publisher={McGraw-Hill Book Co.},
        address = {New York},
        edition={2}
	}

@article{blatter1994vortices,
  title={Vortices in high-temperature superconductors},
  author={Blatter, Gianni and Feigel'man, Mikhail V and Geshkenbein, Vadim B and Larkin, Anatoly I and Vinokur, Valerii M},
  journal={Rev. Mod. Phys.},
  volume={66},
  number={4},
  pages={1125},
  year={1994},
  publisher={APS}
}

@phdthesis{romanov_phdthesis,
    author = {Romanov, Artur},
    title = {Superconducting coated conductors for proton beam screens in high-energy particle accelerators},
    school = {Universitat Autònoma de Barcelona},
    year = {2022}
}

@article{puig2024impact,
  title={Impact of high growth rates on the microstructure and vortex pinning of high-temperature superconducting coated conductors},
  author={Puig, Teresa and Gutierrez, Joffre and Obradors, Xavier},
  journal={Nat. Rev. Phys.},
  volume={6},
  number={2},
  pages={132--148},
  year={2024},
  publisher={Nature Publishing Group UK London}
}

@article{llordes2012nanoscale,
  title={Nanoscale strain-induced pair suppression as a vortex-pinning mechanism in high-temperature superconductors},
  author={Llordes, Anna and Palau, A and G{\'a}zquez, J and Coll, M and Vlad, R and Pomar, A and Arbiol, Jordi and Guzman, Roger and Ye, S and Rouco, V and others},
  journal={Nat. Mater.},
  volume={11},
  number={4},
  pages={329--336},
  year={2012},
  publisher={Nature Publishing Group UK London}
}

@article{maiorov2009synergetic,
  title={Synergetic combination of different types of defect to optimize pinning landscape using \text{BaZrO$_3$}-doped \text{YBa$_2$Cu$_3$O$_7$}},
  author={Maiorov, B and Baily, SA and Zhou, H and Ugurlu, O and Kennison, JA and Dowden, PC and Holesinger, TG and Foltyn, SR and Civale, L},
  journal={Nat. Mater.},
  volume={8},
  number={5},
  pages={398--404},
  year={2009},
  publisher={Nature Publishing Group UK London}
}

@article{Calatroni_Copper,
  author = {Calatroni, S},
  title = {Materials $\&$ Properties: Thermal $\&$ Electrical
  Characteristics},
  journal = {arXiv.2006.02842},
  year = {2020},
  doi = {10.48550/arXiv.2006.02842},
  url = {https://cds.cern.ch/record/2723215},
  note = {Contribution to the CAS - CERN Accelerator School: Vacuum for Particle Accelerators, 6-16 June 2017, Glumsl\"ov, Sweden},
}

@article{sekitani2004upper,
  title={Upper critical field for optimally-doped \text{YBa$_2$Cu$_3$O$_{7-\delta}$}},
  author={Sekitani, Tsuyoshi and Miura, N and Ikeda, Saiko and Matsuda, YH and Shiohara, Y},
  journal={Physica B},
  volume={346},
  pages={319--324},
  year={2004},
  publisher={Elsevier}
}

@article{werthamer1966,
  author =        {Werthamer, N R and Helfand, E and Hohenberg, P C},
  journal =       {Phys. Rev.},
  pages =         {295--302},
  title =         {Temperature and Purity Dependence of the
                   Superconducting Critical Field {{Hc2}}. {{III}}.
                   {{Electron}} Spin and Spin-Orbit Effects},
  volume={147},
  issue={1},
  year={1966},
  publisher={APS},
  url = {https://doi.org/10.1103/PhysRev.147.295}
}

@article{maki1964behavior,
  title={The behavior of superconducting thin films in the presence of magnetic fields and currents},
  author={Maki, Kazumi},
  journal={Prog. Theor. Phys.},
  volume={31},
  number={5},
  pages={731--741},
  year={1964},
  publisher={Oxford University Press}
}

@article{varshney1996coherence,
  title={Coherence lengths and magnetic penetration depths in \text{YBa$_2$Cu$_3$O$_7$} and \text{YBa$_2$Cu$_4$O$_8$} superconductors},
  author={Varshney, Dinesh and Singh, RK and Shah, Sanjay},
  journal={J. Supercond.},
  volume={9},
  number={6},
  pages={629--635},
  year={1996},
  publisher={Springer}
}

@article{gupta1991order,
  title={Order-disorder-driven change in hole concentration and superconductivity in \text{YBa$_2$Cu$_3$O$_{6.5}$}},
  author={Gupta, Raju P and Gupta, Mich{\`e}le},
  journal={Phys. Rev. B},
  volume={44},
  number={6},
  pages={2739},
  year={1991},
  publisher={APS}
}

@article{bonn1992evidence,
  title={Evidence for rapid suppression of quasiparticle scattering below $\text{T}_c$ in \text{YBa$_2$Cu$_3$O$_{7- \delta}$}},
  author={Bonn, DA and Dosanjh, P and Liang, Ruixing and Hardy, WN},
  journal={Phys. Rev. Lett.},
  volume={68},
  number={15},
  pages={2390},
  year={1992},
  publisher={APS}
}

@article{bonn1993microwave,
  title={Microwave determination of the quasiparticle scattering time in \text{YBa$_2$Cu$_3$O$_{6.95}$}},
  author={Bonn, DA and Liang, Ruixing and Riseman, TM and Baar, DJ and Morgan, DC and Zhang, Kuan and Dosanjh, P and Duty, TL and MacFarlane, A and Morris, GD and others},
  journal={Phys. Rev. B},
  volume={47},
  number={17},
  pages={11314},
  year={1993},
  publisher={APS}
}

@article{ramshaw2015quasiparticle,
  title={Quasiparticle mass enhancement approaching optimal doping in a \text{high-T$_c$} superconductor},
  author={Ramshaw, BJ and Sebastian, SE and McDonald, RD and Day, James and Tan, BS and Zhu, Z and Betts, JB and Liang, Ruixing and Bonn, DA and Hardy, WN and others},
  journal={Science},
  volume={348},
  number={6232},
  pages={317--320},
  year={2015},
  publisher={American Association for the Advancement of Science}
}

@article{nicholls2025doping,
  title={Doping dependence of the low-temperature planar carrier density in overdoped \text{YBa$_2$Cu$_3$O$_{7-\delta}$}},
  author={Nicholls, Rebecca and Hinlopen, RDH and Ayres, Jake and Kotte, Tommy and F{\"o}rster, T and Park, Joonbum and Sourd, Jeremy and Carrington, Antony and Hussey, NE},
  journal={Phys. Rev. B},
  volume={112},
  number={6},
  pages={064511},
  year={2025},
  publisher={APS}
}

@article{badoux2016change,
  title={Change of carrier density at the pseudogap critical point of a cuprate superconductor},
  author={Badoux, Sven and Tabis, Wojciech and Lalibert{\'e}, Francis and Grissonnanche, Ga{\"e}l and Vignolle, Baptiste and Vignolles, David and B{\'e}ard, Jerome and Bonn, DA and Hardy, WN and Liang, R and others},
  journal={Nature},
  volume={531},
  number={7593},
  pages={210--214},
  year={2016},
  publisher={Nature Publishing Group UK London}
}

@article{ghigo2025heavy,
  title={Heavy ion irradiation effects on the high-frequency properties of \text{YBCO} and \text{Nb$_3$Sn} thin films},
  author={Ghigo, Gianluca and Fracasso, Michela and Gerbaldo, Roberto and Torsello, Daniele and Fonnesu, Dorothea and Fretto, Matteo and Pira, Cristian and De Leo, Natascia and Gozzelino, Laura},
  journal={Superconductivity},
  volume={13},
  pages={100149},
  year={2025},
  publisher={Elsevier}
}

@article{ghigo2026combined,
  title={Combined Microwave Analysis of Vortex Pinning and \text{HAADF-STEM} Structural Characterization of \text{YBCO} Films with Columnar Defects},
  author={Ghigo, Gianluca and Scuderi, Mario and Fracasso, Michela and Gerbaldo, Roberto and Torsello, Daniele and Gozzelino, Laura},
  journal={Superconductivity},
  pages={100265},
  year={2026},
  publisher={Elsevier}
}

@article{godeke2006general,
  title={A general scaling relation for the critical current density in \text{Nb$_3$Sn}},
  author={Godeke, A and ten Haken, B and ten Kate, H H J and Larbalestier, D C},
  journal={Supercond. Sci. Technol.},
  volume={19},
  number={10},
  pages={R100--R116},
  year={2006}
}

@article{okada2021electronic,
  title={Electronic states and energy dissipations of vortex core in pure \text{FeSe} single crystals investigated by microwave surface impedance measurements},
  author={Okada, Tatsunori and Imai, Yoshinori and Urata, Takahiro and Tanabe, Yoichi and Tanigaki, Katsumi and Maeda, Atsutaka},
  journal={J. Phys. Soc. Jpn.},
  volume={90},
  number={9},
  pages={094704},
  year={2021},
  publisher={The Physical Society of Japan}
}

@article{benedikt2025future,
  title={\text{F}uture \text{C}ircular \text{C}ollider feasibility study report: Volume 2 Accelerators, technical infrastructure and safety},
  author={Benedikt, Michael and Zimmermann, F and Auchmann, B and Bartmann, W and Burnet, JP and Carli, C and Chanc{\'e}, A and Craievich, P and Giovannozzi, M and Grojean, C and others},
  journal={Eur. Phys. J. Spec. Top.},
  volume={234},
  number={19},
  pages={5713-6197},
  year={2025},
  publisher={Springer},
  doi={https://doi.org/10.1140/epjs/s11734-025-01967-4}
}

@article{CAROLI1964307,
title = {Bound Fermion states on a vortex line in a type \text{II} superconductor},
journal = {Phys. Lett.},
volume = {9},
number = {4},
pages = {307-309},
year = {1964},
issn = {0031-9163},
doi = {https://doi.org/10.1016/0031-9163(64)90375-0},
url = {https://www.sciencedirect.com/science/article/pii/0031916364903750},
author = {C. Caroli and P.G. {De Gennes} and J. Matricon}
}

@ARTICLE{Leveratto_2025,
  author={Leveratto, Alessandro and Saba, Aisha and Bernini, Cristina and Loria, Federico and Cialone, Matteo and Malagoli, Andrea and Calatroni, Sergio and Bellingeri, Emilio},
  journal={IEEE Trans. Appl. Supercond.}, 
  title={\text{HTS} for \text{F}uture \text{C}ircular \text{C}ollider Beamscreen: New Moderate High-Pressure Reaction for the Synthesis of \text{Tl-1223}}, 
  year={2025},
  volume={35},
  number={5},
  pages={1-5},
  doi={10.1109/TASC.2025.3549739}
}

@article{Calatroni_2017,
doi = {10.1088/1361-6668/aa6bd0},
url = {https://doi.org/10.1088/1361-6668/aa6bd0},
year = {2017},
month = {jun},
publisher = {IOP Publishing},
volume = {30},
number = {7},
pages = {075002},
author = {Calatroni, S and Bellingeri, E and Ferdeghini, C and Putti, M and Vaglio, R and Baumgartner, T and Eisterer, M},
title = {Thallium-based high-temperature superconductors for beam impedance mitigation in the \text{F}uture \text{C}ircular \text{C}ollider},
journal = {Supercond. Sci. Technol.},
}

@article{Leveratto_2020,
doi = {10.1088/1361-6668/ab7fbd},
url = {https://doi.org/10.1088/1361-6668/ab7fbd},
year = {2020},
publisher = {IOP Publishing},
volume = {33},
number = {5},
pages = {054004},
author = {Leveratto, A and Saba, A and Holleis, S and Himmerlich, M and Henrist, B and Fernandez-Peña, S and Moros, A and Bernardi, J and Eisterer, M and Bernini, C and Vaglio, R and Putti, M and Ferdeghini, C and Calatroni, S and Bellingeri, E},
title = {\text{F}uture \text{C}ircular \text{C}ollider beam screen: progress on \text{Tl-1223} \text{HTS} coating},
journal = {Supercond. Sci. Technol.},
}

@article{magalotti2026microwave,
  title={Microwave surface resistance of \text{Tl-1223} films in a dc magnetic field},
  author={Magalotti, Alessandro and Alimenti, Andrea and Bellingeri, Emilio and Bernini, Cristina and Calatroni, Sergio and Leveratto, Alessandro and Silva, Enrico and Torokhtii, Kostiantyn and Vaglio, Ruggero and Garc{\'\i}a, Pablo Vidal and others},
  journal={IEEE Trans. Appl. Supercond.},
  year={2026},
  publisher={IEEE},
  volume={36},
  number={5},
  pages={1-5},
  doi={10.1109/TASC.2026.3662298}
}

@article{ghigo2023vortex,
  title={Vortex dynamics in \text{NbTi} films at high frequency and high \text{DC} magnetic fields},
  author={Ghigo, Gianluca and Torsello, Daniele and Gozzelino, Laura and Fracasso, Michela and Bartoli, Mattia and Pira, Cristian and Ford, Davide and Marconato, Giovanni and Fretto, Matteo and De Carlo, Ivan and others},
  journal={Sci. Rep.},
  volume={13},
  number={1},
  pages={9315},
  year={2023},
  publisher={Nature Publishing Group UK London}
}

@article{silva2017vortices,
  title={Vortices at microwave frequencies},
  author={Silva, Enrico and Pompeo, Nicola and Dobrovolskiy, Oleksandr V},
  journal={Phys. Sci. Rev.},
  volume={2},
  number={10},
  pages={20178004},
  year={2017},
  publisher={De Gruyter}
}

@article{puig2019coated,
  title={Coated conductor technology for the beamscreen chamber of future high energy circular colliders},
  author={Puig, T and Krkoti{\'c}, Patrick and Romanov, Artur and O’Callaghan, J and Zanin, DA and Neupert, H and Pinto, PC and Demolon, P and Costa, A Granadeiro and Taborelli, M and others},
  journal={Supercond. Sci. Technol.},
  volume={32},
  number={9},
  pages={094006},
  year={2019},
  publisher={IOP Publishing}
}

@article{ahn2022biaxially,
  title = {Biaxially Textured $\text{YB}a_2\text{Cu}_3\text{O}_{7\ensuremath{-}x}$ Microwave Cavity in a High Magnetic Field for a Dark-Matter Axion Search},
  author = {Ahn, Danho and Kwon, Ohjoon and Chung, Woohyun and Jang, Wonjun and Lee, Doyu and Lee, Jhinhwan and Youn, Sung Woo and Byun, HeeSu and Youm, Dojun and Semertzidis, Yannis K.},
  journal = {Phys. Rev. Appl.},
  volume = {17},
  issue = {6},
  pages = {L061005},
  numpages = {6},
  year = {2022},
  publisher = {American Physical Society},
  doi = {10.1103/PhysRevApplied.17.L061005},
  url = {https://link.aps.org/doi/10.1103/PhysRevApplied.17.L061005}
}

@article{kim2021cosmic,
  title={Cosmic axion force},
  author={Kim, Dongok and Kim, Younggeun and Semertzidis, Yannis K and Shin, Yun Chang and Yin, Wen},
  journal={Phys. Rev. D},
  volume={104},
  number={9},
  pages={095010},
  year={2021},
  publisher={APS}
}

@article{sikivie1985detection,
  title={Detection rates for ‘‘invisible’’-axion searches},
  author={Sikivie, Pierre},
  journal={Phys. Rev. D},
  volume={32},
  number={11},
  pages={2988},
  year={1985},
  publisher={APS}
}

@article{semertzidis2022axion,
  title={Axion dark matter: How to see it?},
  author={Semertzidis, Yannis K and Youn, SungWoo},
  journal={Sci. Adv.},
  volume={8},
  number={8},
  pages={eabm9928},
  year={2022},
  publisher={American Association for the Advancement of Science}
}

@article{Cervantes_2024,
  title = {Deepest sensitivity to wavelike dark photon dark matter with superconducting radio frequency cavities},
  author = {Cervantes, R. and Aumentado, J. and Braggio, C. and Giaccone, B. and Frolov, D. and Grassellino, A. and Harnik, R. and Lecocq, F. and Melnychuk, O. and Pilipenko, R. and Posen, S. and Romanenko, A.},
  journal = {Phys. Rev. D},
  volume = {110},
  issue = {4},
  pages = {043022},
  numpages = {10},
  year = {2024},
  publisher = {American Physical Society},
  doi = {10.1103/PhysRevD.110.043022},
  url = {https://link.aps.org/doi/10.1103/PhysRevD.110.043022}
}

@article{ahyoune2025rades,
  title={\text{RADES} axion search results with a high-temperature superconducting cavity in an 11.7 \text{T} magnet},
  author={Ahyoune, Saiyd and Melc{\'o}n, A {\'A}lvarez and Cuendis, S Arguedas and Calatroni, Sergio and Cogollos, Cristian and D{\'\i}az-Morcillo, Alejandro and D{\"o}brich, B and Gallego, Juan Daniel and Garc{\'\i}a-Barcel{\'o}, Jos{\'e} Mar{\'\i}a and Gimeno, B and others},
  journal={J. High Energy Phys.},
  volume={2025},
  number={4},
  pages={1--23},
  year={2025},
  publisher={Springer}
}

@article{torokhtii2023concept,
  title={Concept and preliminary design of dielectric resonator for anisotropic measurement of the surface impedance},
  author={Torokhtii, Kostiantyn and Alimenti, Andrea and Garc{\'\i}a, Pablo Vidal and Pompeo, Nicola and Silva, Enrico},
  journal={Acta IMEKO},
  volume={12},
  number={3},
  pages={1--6},
  year={2023}
}

@book{kajfez1986,
  title = {Dielectric Resonators},
  author = {Kajfez, D and Guillon, P},
  year = {1986},
  publisher = {Noble Publishing Corp},
  address={Atlanta},
  edition={2}
}

@article{kobayashi1980,
  title = {Resonant Modes of a Dielectric Rod Resonator Short-Circuited at Both Ends by Parallel Conducting Plates},
  author = {Kobayashi, Yoshio and Tanaka, S},
  year = 1980,
  journal = {IEEE Trans. Microw. Theory Tech.},
  volume = {28},
  number = {10},
  pages = {1077--1085},
  publisher = {IEEE}
}

@article{altangerel2025thermal,
  title={Thermal Hall conductivity in the strongest cuprate superconductor: estimate of the mean free path in the trilayer cuprate $\text{HgBa}_2\text{Ca}_2\text{Cu}_3\text{O}_{8+\delta}$},
  author={Altangerel, Munkhtuguldur and Barth{\'e}lemy, Quentin and Lefran{\c{c}}ois, {\'E}tienne and Baglo, Jordan and Mezidi, Manel and Grissonnanche, Ga{\"e}l and Vallipuram, Ashvini and Campillo, Emma and Forget, Anne and Colson, Doroth{\'e}e and others},
  journal={Physical Review B},
  volume={112},
  number={1},
  pages={014522},
  year={2025},
  publisher={APS}
}

@article{zhang2001giant,
  title={Giant enhancement of the thermal Hall conductivity $\kappa_{xy}$ in the superconductor $\text{YBa}_2\text{Cu}_3\text{O}_7$},
  author={Zhang, Y and Ong, NP and Anderson, PW and Bonn, DA and Liang, R and Hardy, WN},
  journal={Physical review letters},
  volume={86},
  number={5},
  pages={890},
  year={2001},
  publisher={APS}
}

\end{document}